\documentclass{article}
\usepackage[utf8]{inputenc} 
\usepackage[T1]{fontenc}    
\usepackage{tikz}
\usepackage{algorithm}
\usepackage{algpseudocode}
\usepackage{float}
\usepackage{amssymb}
\usepackage{amsmath}
\usepackage{hyperref}
\usepackage{mathtools}
\usepackage{graphicx}
\usepackage{subcaption}
\usepackage{siunitx}
\usepackage{booktabs}
\usepackage{tikz-cd}
\usepackage{stix}
\usepackage{bm}
\usepackage{amsbsy}
\usepackage{amsthm}
\usepackage{arxiv}
\usepackage{xspace}
\usepackage{xurl}

\usepackage[numbers]{natbib}        

\title{Black-box and grey-box models for wastewater inflow time series forecasting}

\date{} 					

\author{
  \begin{tabular}{@{}c@{\quad}c@{\quad}c@{}}
  \href{https://orcid.org/0009-0005-1029-7949}{\includegraphics[scale=0.06]{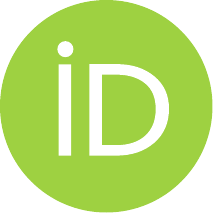}\hspace{1mm}Stefania Trentin\textsuperscript{$1,$}}\thanks{Corresponding author e-mail: \texttt{stefania.trentin@dlr.de}} &
  \href{https://orcid.org/0009-0009-6943-5524}{\includegraphics[scale=0.06]{orcid.pdf}\hspace{1mm}Constantin Heim\textsuperscript{$2,$}} &
  {\hspace{1mm}Lukas Frank\textsuperscript{$2,$}} \\
    \href{https://orcid.org/0009-0009-6325-3578}{\includegraphics[scale=0.06]{orcid.pdf}\hspace{1mm}Marco Mattuschka\textsuperscript{$1,$}} &
    \href{https://orcid.org/0000-0003-0804-2726}{\includegraphics[scale=0.06]{orcid.pdf}\hspace{1mm}Nora Elhaus\textsuperscript{$2,$}} &
    \href{https://orcid.org/0000-0002-8820-466X}{\includegraphics[scale=0.06]{orcid.pdf}\hspace{1mm}Alexander Popp\textsuperscript{$1,3$}}\\
    \href{https://orcid.org/0000-0002-2814-0027}{\includegraphics[scale=0.06]{orcid.pdf}\hspace{1mm}Max von Danwitz\textsuperscript{$1$}} 
  \end{tabular}
  \\
  \vspace{3pt}
  \textsuperscript{$1$} German Aerospace Center (DLR), Institute for the Protection of Terrestrial Infrastructures,\\
  53757 Sankt Augustin, Germany\\
  \textsuperscript{$2$} Friedrich-Alexander-Universität Erlangen-Nürnberg Chair of Energy Process Engineering,\\ 
 90429 Nuremberg, Germany\\
  \textsuperscript{$3$} University of the Bundeswehr Munich, Institute for Mathematics and Computer-Based Simulation (IMCS),\\
  85577 Neubiberg, Germany
}

\renewcommand{\shorttitle}{Wastewater inflow time series forecasting}

\begin{document}

\maketitle

\begin{abstract}
Forecasting inflow volume and composition at wastewater treatment plants (WWTPs) is essential for effective and reliable process optimization. Due to frequent sharp fluctuations in inflow time series, especially after heavy rainfall events, wastewater inflow and composition prediction remains a challenging task. We propose two data-driven models for day-ahead (36-hour) forecasts and compare their prediction performance. The models were trained and evaluated on data from two WWTPs in Germany.  A systematic comparison of the models is conducted using error-based metrics and performance criteria, such as interpretability. The first model, a black-box Feed Forward Neural Network, has high flexibility, which leads to good forecast accuracy, especially in the long term. The second model, a grey-box Generalized Additive Model for Location Scale and Shape, has high interpretability, is especially accurate in the short term and produces probabilistic forecasts. The models were developed for integration into digital twins of the WWTPs, supporting continuous monitoring and real-time proactive management of the plants. The study demonstrates that day-ahead predictions are feasible with both models and provide reliable forecasts under a wide range of weather conditions. For COD, 15-minute time series were reconstructed from weekly measurement data, so the performance results should be interpreted as a feasibility study. Prolonged intense weather conditions were simulated in an exploratory, synthetic stress test to examine model robustness and ability to support critical scenario analysis. While this scenario is based on manufactured data, it suggests the potential of data-driven models for integration into digital twins of complex systems such as WWTPs.
\end{abstract}

\keywords{Time series forecasting \and Neural Networks\and Probabilistic forecasting\and Wastewater treatment}

\section{Introduction}\label{sec1}

\begin{figure}[!h]
\includegraphics[width=\textwidth]{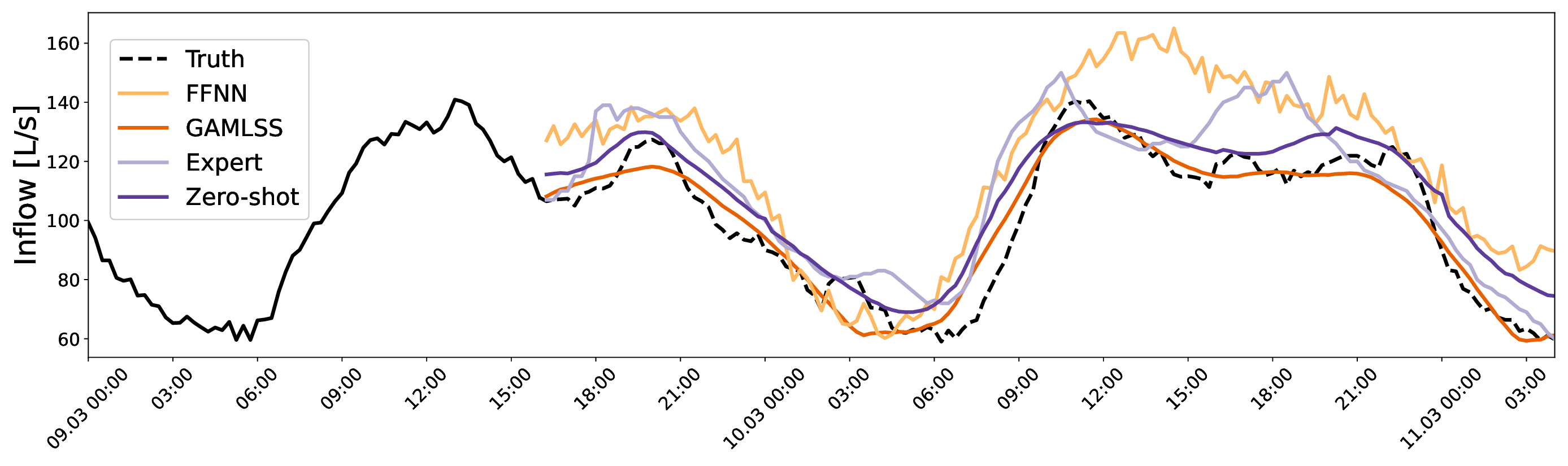}
{\caption{Visualization of the inflow prediction for 36 hours generated by a zero-shot model, two data-driven models and human experts}\label{fig:4curves}}
\end{figure}

In data analytics, descriptive, predictive and prescriptive models serve complementary roles in suppor\-ting complex decision-making processes. While descriptive approaches enhance system understanding by extracting insights from historical data, predictive models anticipate future outcomes, enabling proactive management of complex systems such as wastewater treatment. Within predictive mo\-deling, time series forecasting plays a central role in strengthening system resilience by improving preparedness and promoting sustainability through optimized operations, while integration into an operational digital twin provides an element of prescriptive analytics.
Figure \ref{fig:4curves} presents four distinct approaches to inflow prediction for wastewater treatment plants, spanning zero-shot models, data-driven models and expert judgement. A zero-shot model, here Chronos2 based on the work of \cite{ansari2024chronos}, generates forecasts for new systems without requiring any task-specific training data, relying instead on pre-trained knowledge and generalizable patterns. The two data-driven models illustrated in the figure are trained on historical data: one employs a black-box approach based on a Feed Forward Neural Network (FFNN), while the other follows a grey-box approach using a Generalized Additive Model for Location Scale and Shape (GAMLSS). Additionally, domain experts, provided with a 36-hour histo\-rical data interval, were asked to predict the subsequent 36-hour inflow trend. From six received answers we derived the ``Expert'' curve, which is included in the figure below as a visual reference.

Wastewater treatment belongs to the most energy-intensive sectors within municipal infrastructures, with data from European countries indicating that approximately $1\%$ of national energy consumption is attributable to wastewater treatment \cite{longo16}. Within the treatment process, aeration of activated sludge, essential for maintaining microbial health during biological treatment, is estimated to be responsible for 50\% to 90\% of a plant's total energy consumption \cite{drewnowski19}, \cite{tokos21}, \cite{li19}, implying that the energy optimization of this step offers the largest potential for energy savings. 
Model predictive control strategies have demonstrated that an efficient prioritization of aeration during periods of low electricity prices not only reduces costs but can also contribute to the overall stability of the local electrical grid \cite{stentoft19}. Furthermore, biogas produced during anaerobic sludge treatment can be used in combined heat and power (CHP) systems \cite{hamda25}, enabling wastewater treatment plants (WWTPs) to store energy in the form of sludge, cosubstrate and gas \cite{hubert24}. This can serve as a building block for the plant's resilience \cite{pankow24} and help further stabilize the electricity grid. 
Unlike many industries which rely on regular supplies of raw materials with stable quality, WWTPs must manage a highly fluctuating inflow \cite{giberti24}. Consequently, accurate prediction of inflow volume and wastewater composition is essential for effective and reliable process optimization. In particular, inlet chemical oxygen demand (COD) has been identified as one of the most critical parameters for enhancing WWTP efficiency \cite{alavi22}, especially to avoid energy-intensive over-aeration while still ensuring compliance with treatment quality standards \cite{man19}. 
In combined sewer systems, where rainfall enters the sewer network through the catchment \cite{gernaey11}, both intense rainfall events and extended dry periods pose risks to the proper operation of WWTPs \cite{pankow24}. A reliable forecasting model should help assess the impacts and vulnerabilities associated with extreme weather conditions, thereby supporting preparedness and enhancing the plant's resilience.

Accurate forecasting of inflow volume and COD remains a significant challenge due to the frequent and sharp fluctuations inherent in the time series, particularly following intense rainfall events \cite{man19}, \cite{sonnenschein23}. Furthermore, data from WWTPs exhibit non-linear, non-stationary and autocorrelated patterns \cite{newhart19}, which represent a challenge for reliable predictions. During dry periods, inflow dynamics are primarily governed by periodic patterns \cite{sonnenschein23} driven by household and industrial water consumption, as well as shifts in usage behavior and production schedules over weekends \cite{giberti24}. In combined sewer systems, precipitation measurements and weather forecasts are essential for accurate short- to medium-term inflow predictions \cite{pedersen16}. The impact of intense rainfall events on inflow dynamics is attenuated but prolonged over time by the buffering capacity of storage elements distributed along the network, resulting in  non-linear relationships between precipitation and inflow vo\-lume \cite{sonnenschein23}.  

WWTPs generate and store vast amounts of operational data, which can serve as a foundation for developing models to improve WWTP operation \cite{newhart19}. However, these models must be computationally efficient to deliver predictions for real-time control \cite{sonnenschein23}. Additionally, incorporating model uncertainty quantification is essential to support complex decision-making \cite{stentoft19} while transparency and interpretability increase trust and foster acceptance among practitioners \cite{sonnenschein23}, \cite{vaughan21}.

Both deterministic hydrodynamic models and machine learning approaches have been applied in the literature for wastewater inflow forecasting \cite{garcia15}, \cite{giberti24}, \cite{salvadore15}, \cite{sonnenschein23}. Deterministic (white-box) models, however, require extensive input data for parametrization and significant expert knowledge regarding the sewer network topology, as well as detailed information on soil composition and demographic characteristics of the catchment area \cite{giberti24}, \cite{salvadore15}. In contrast, machine learning (black- and grey-box) models are inherently data-driven models which rely on historical data and can be trained and adapted to different plants without requiring deep expert knowledge \cite{bishop06}. To predict wastewater inflow volume as well as pollutant load and chemical composition, several machine learning approaches have been employed in the literature. Support Vector Regression has been applied to capture non-linear relationships among variables and predict daily COD values \cite{ramkumar24}. Random Forests have also been used to combine multiple models, improving prediction accuracy through ensemble learning \cite{zhou19}. Artificial Neural Networks (ANNs) are well-established deep learning methods in wastewater forecasting. 
Among various architectures, convolutional ANNs and autoregressive ANNs have been applied for inflow and COD prediction \cite{wang19}, \cite{ghazouli21}. Long Short-Term Memory networks, a type of recurrent neural network, are particularly popular for time series analysis and forecasting and have been applied to wastewater treatment across multiple studies \cite{zhang18}, \cite{kang20}, \cite{cheng20}. Recently, explainable deep learning models have also been explored \cite{huaibo25}. 

Due to the differences in input data, temporal resolution, target variables, and prediction horizons, direct comparison across the variety of available models remains challenging. A first systematic comparison was conducted by \cite{giberti24} using a benchmark dataset generated by \cite{saagi17}, whereas \cite{barbera25} focused on the ability of different models to predict inflow after extreme rain events. 

In this context, the major contribution of the present study lies in the comparative assessment of two forecasting models for wastewater inflow volume and COD using historical real-world data from two WWTPs located in southern Germany. To ensure a comprehensive and nuanced comparison, we employ a multifaceted evaluation framework, incorporating classical performance metrics such as root mean squared error (RMSE), weights derived from a simple ensemble model, and statistical significance tests. Specifically, we compare an ANN (black-box) with a grey-box model based on daily and seasonal trends. The latter was first introduced by \cite{sonnenschein23} for intra-day inflow forecasting with a prediction horizon of $\SI{2.5}{h}$. A further contribution of this work is to explore longer-term predictions' feasibility for the integration with a digital twin of the WWTP for real-time proactive management of the plant's operations. Motivated by the energy market, where day-ahead price forecasts typically cover  36 hours, we set the forecast horizon for both inflow volume and COD concentration to 36 hours with 15-minute time resolution. 

FFNNs are a class of ANNs and can approximate both linear and non-linear functions, making them well-suited to capture the complex dependencies between input and output variables \cite{hornik89}.  In this study, an FFNN is employed to predict both inflow volume and COD using weather forecasts, past rainfall data, and past measurements of the target variables as inputs. The two variables are predicted simultaneously across all 144 time steps in the forecast horizon, so that each time step is predicted in parallel and independently of the others. 
The grey-box model is a GAMLSS, which provides probabilistic forecasts for one-dimensional outputs, that is, inflow and COD are estimated separately. This probabilistic approach aims to estimate the full probability distribution, delivering for each predicted time step not only a point forecast but also a confidence interval. Predictions for each time step are computed sequentially, so that each step is informed by the model's previous predictions. The input features include past measurements of the target variable, past precipitation levels and weather forecasts, and in addition time-of-day and day-of-week indicators, which are key to reproducing the periodic patterns observed in the data. In this work, we extend the original model proposed by \cite{sonnenschein23} in two key aspects: first, by applying it to predict COD concentration from augmented data, and second, by investigating the feasibility of forecasting over a 36-hour horizon, compared to the $2.5$-hour window used in the original study \cite{sonnenschein23}. 

The two models are trained and evaluated separately on data from two WWTPs located in southern Germany, classified as size classes 4a and 4b, respectively \cite{AbwV}. Throughout the study, the two plants are referred to as \textit{Plant A} and \textit{Plant B}, respectively, to ensure anonymity. The remainder of the paper is organized as follows: the models and the comparison criteria are described in Section \ref{sec:methods}, while the data used in this study are presented in Section \ref{sec:data}. Experimental results are reported in Sections \ref{sec:results}, \ref{sec:scenario}, \ref{sec:probabilisticAnalysis}  and discussed in Section \ref{sec:discussion}.

\section{Methodology}\label{sec:methods}


Over the past decades, FFNN models and other deep learning methods have been extensively employed for time series prediction tasks. Due to their ability to approximate linear and non-linear functions, FFNNs are applied in various areas of forecasting \cite{zhang1998}, \cite{munoz-zavala2024}, including water quality prediction in rivers, lakes, as well as in the inflow of WWTPs \cite{chen2020}, \cite{jadhav2023}. Moreover, such forecasting models remain a focus of current research \cite{zhang2019}, \cite{najafzadeh2019}. In this work, a multivariate model is used to simultaneously predict inflow and COD, which is a key parameter for energy demand in biological treatment.

The probabilistic GAMLSS model was first applied to wastewater modeling in \cite{sonnenschein23} to address the non-linear relationship observed between precipitation and WWTP inflow, which is caused by the buffering capacity of storage tanks distributed along the sewer network. Although our study does not involve data from the sewer system itself, we selected this model for its ability to capture daily and seasonal patterns using linear and quadratic splines, as well as for its ca\-pa\-ci\-ty to deliver probabilistic forecasting. 

\subsection{FFNN Model}\label{sec:FFNN}
In an FFNN, information flows strictly in one direction, from the input layer through one or more hidden layers to the output layer, with no feedback or backward information flow to any previous layers \cite{munoz-zavala2024}, \cite{zhang1998}, \cite{chen2020}. 
This is a key difference from recurrent neural network architectures, such as Long Short-Term Memory (LSTM) models \cite{hrnjica2019}.
During training, weights and biases for each neuron are updated using backpropagation, which aims to minimize a loss function by following the direction of steepest descent \cite{munoz-zavala2024}, \cite{jadhav2023}. In this study, we choose the Mean Squared Error (MSE) between the predicted and true values as the loss function.

\subsubsection{FFNN implementation}

The FFNN model is implemented in Python using PyTorch and scikit-learn  \cite{paszke2019}, \cite{pedregosa2011}. At each time step, the  input consists of the past 36 hours of inflow and COD measurements, the precipitation forecast for the next 36 hours, and the mean  precipitation over the preceding 24 hours. To capture yearly and weekly seasonality effects, sine-cosine encoded day-of-year, day-of-week and time-of-day values are added, see \cite{bansal2025}. 
All input values are normalized to $[-1, 1]$ by applying a range scaler \cite{chen2020}.

Wastewater inflow and COD are forecast simultaneously by a single FFNN with a Rectified Linear Unit (ReLU)  activation function, producing a multivariate forecast, with both variables included in the output layer. For each variable, a multi-horizon forecast is implemented for the next 36 hours at a 15-minute interval, resulting in an output layer of size 288 \cite{mendis2024}. Hyperparameter tuning was performed with the Optuna framework \cite{akiba2019} as explained in Appendix \ref{sec:ffnnTraining}. 

\subsection{GAMLSS Model}\label{sec:GAMLSS}

The GAMLSS model \cite{rigby05} estimates the parameters $(\theta_1, \dots, \theta_p)$ that cha\-racterize a chosen probability density function $f(Y; \theta_1, \dots, \theta_p)$ for a real-valued target variable $Y$, here inflow and COD. 
Unlike classical linear regression, which models only the expected value, GAMLSS allows the entire conditional probability distribution to depend on the input variables $\mathbf{x}\in\mathbb{R}^d$, such that
\begin{equation}
Y\mid\mathbf{x}\sim f(\cdot;\theta_1(\mathbf{x}),\dots,\theta_p(\mathbf{x})).
\end{equation}
Each parameter $\theta_i(\mathbf{x})$ is modeled as a linear combination of the input variables $\mathbf{x}$ with coefficient vector $\boldsymbol{\beta}_i\in\mathbb{R}^d$, using a monotonic link function $g_i:\mathbb{R}\rightarrow\mathbb{R}$ 
\begin{equation}\label{eq:gamlss}
g_i(\theta_i(\mathbf{x}))=\mathbf{x}^{\top}\boldsymbol{\beta}_i,
\qquad i=1,\dots,p.
\end{equation}
The parameter $\theta_i$ is then obtained by inverting the monotonic function $g_i$.
For time-series forecasting, the input variables $\mathbf{x}_t$ may include past observations and other time-dependent covariates, resulting in time-varying distribution parameters.
Note that, as in \cite{sonnenschein23}, we restrict our use of the GAMLSS model to its linear component, omitting the non-parametric part of the original definition \cite{rigby05} to enhance model interpretability. 
As in \cite{sonnenschein23}, we adopt Johnson's SU (JSU) \cite{johnson49} distribution as the probability distribution for both inflow and, due to its versatility,  COD. The JSU density function $f(\cdot;\gamma,\xi,\delta,\lambda)$ is characterized by four parameters: the location parameter $\xi\in\mathbb{R}$, the scale parameter $\lambda>0$, and the shape parameters $\gamma\in\mathbb{R}$ and $\delta>0$, which influence skewness and kurtosis. 

For each of the four JSU parameters, Equation \ref{eq:gamlss} is defined as the sum of an autoregressive component and a seasonal component, as proposed by \cite{sonnenschein23}. The autoregressive component captures dependencies of the target variable on past values of the model variables $v \in V$, which include precipitation measurements and forecast, as well as artificial interaction variables, as explained in Section \ref{sec:AR}. The seasonal component accounts for effects of annual seasonality, day of week and time of day by classifying the time variable $t$ using indicator functions $\mathbf{1}_w, \mathbf{1}_d$, which return $1$ if $t$ lies in the corresponding time interval, and a quadratic B-spline basis function $\phi_a \in C^1(\mathbb{R})$, ensuring continuity \cite{ziel16}. The time variable is discretized at 15-minute intervals, according to the measurement frequency at the WWTPs.

The general expression for each transformed parameter $g_i(\theta_i(t))$ at time step $t$ is given by
    \begin{align}
        g_i(\theta_i(t)) & = \sum_{v \in V}\sum_{l \in L_{i,v}}\sum_{\tau \in T_{i,v}} \beta^{AR}_{i,v,l,\tau}\min(v(t-l), \tau) \notag \\
        & + \sum_{a \in S_a}\sum_{w \in S_w}\sum_{d \in S_d}\beta^{S}_{i,a,w,d}\phi_a(t)\mathbf{1}_w(t)\mathbf{1}_d(t). \label{eq:githetaisum}
    \end{align}
Here $v(t)$ denotes the value of a variable $v$ at time $t$, while $L_{i,v}$ represents the set of past time steps to be considered for each parameter $\theta_i$ and variable $v$, and $T_{i,v}$ is a set of thresholds $\tau$ used to clip variable values and reproduce non-linear relationships as explained in Section \ref{sec:AR}. The sets $S_{a},S_{w},S_{d}$ represent the categorical levels for annual season, day of week and time of day, respectively.

Link functions $g_i$ are chosen as in \cite{sonnenschein23}: parameters $\gamma$ and $\delta$ are transformed using shifted and scaled sigmoid functions \cite{han95}, $\lambda$ undergoes a Softplus transformation \cite{dugas00}, while $\xi$ is left untransformed. The hyperparameter tuning and training process is presented in Appendix \ref{sec:tuning}.

\subsubsection{Autoregressive component}\label{sec:AR}
The first addend in Equation \ref{eq:githetaisum} models the relationship between the (transformed) distribution parameter $\theta_i$ and past measured values of both input and target variables. The number of past time steps $L_{i,v}$ considered in the model for each variable and para\-meter is set to a common value across all input variables $v$ and distribution parameter $\theta_i$.

To capture non-linear relationships, as proposed by \cite{sonnenschein23}, globally linear combinations in Equation \ref{eq:gamlss} are replaced by the piece-wise linear functions of Equation \ref{eq:githetaisum}. These functions are defined over equi-spaced intervals of the domain of a variable $v$, determined by the number of thresholds in $T_{i,v}$. Each interval contributes an individual slope $ \beta^{AR}_{i,v,l,\tau}$, with the threshold $\tau = + \infty$ included to represent the globally linear case. Thresholds are defined as in \cite{sonnenschein23}, using equi-spaced intervals between the minimum measurement and the 99th-percentile (or 95th-percentile for precipitation data). The choice of the number of thresholds is presented in Appendix \ref{sec:tuning}. Figure \ref{fig:thresholds} displays an example of thresholds for the (cumulative) precipitation at Plant A. 

In addition to measured and predicted variables, we also consider artificial variables representing cumulative precipitation and interactions between measurement variables. As described by \cite{sonnenschein23}, the buffering capacity of the system is expected to attenuate the immediate impact of precipitation on inflow when inflow rates are already high, and to prolong its effect over time. This interaction is modeled using an artificial variable defined as the product of precipitation and inflow. Due to the diluting effect of precipitation in a combined sewer system, we expect the COD concentration to decrease after an initial peak during prolonged precipitation events. This motivates the inclusion of an artificial interaction variable defined as the product of COD and precipitation. Furthermore, due to the complex hydraulic structure of the sewer network, cumulative precipitation over the preceding hours is expected to influence both inflow and COD. To capture this, another artificial va\-riable, defined as the sum of previous precipitation levels, is incorporated into the model. In conclusion, the variable set $V$ appearing in the first term of Equation \ref{eq:githetaisum} can be listed as 
\begin{equation}\label{eq:AR}
    V = \bigl\{ v_{\mathrm{rain}}, v_{\mathrm{rf}}, v_{\mathrm{target}}, v_{\mathrm{pred}},  v_{\mathrm{inter}} \bigr\}
\end{equation}
where $v_{\mathrm{rain}}$ represents the measured precipitation level, including cumulative rain, $v_{\mathrm{rf}}$ denotes the precipitation levels from the weather forecast, $v_{\mathrm{target}}$ represents the measured values of the target variable, $v_{\mathrm{pred}}$ the values of the target variable predicted by the model at the previous steps and $v_{\mathrm{inter}}$ refers to the artificial interaction variable given by the product of precipitation levels and values of the target variable.

\subsubsection{Seasonal effects component}
\begin{figure}[htbp]
\centering
\includegraphics[width=1\textwidth]{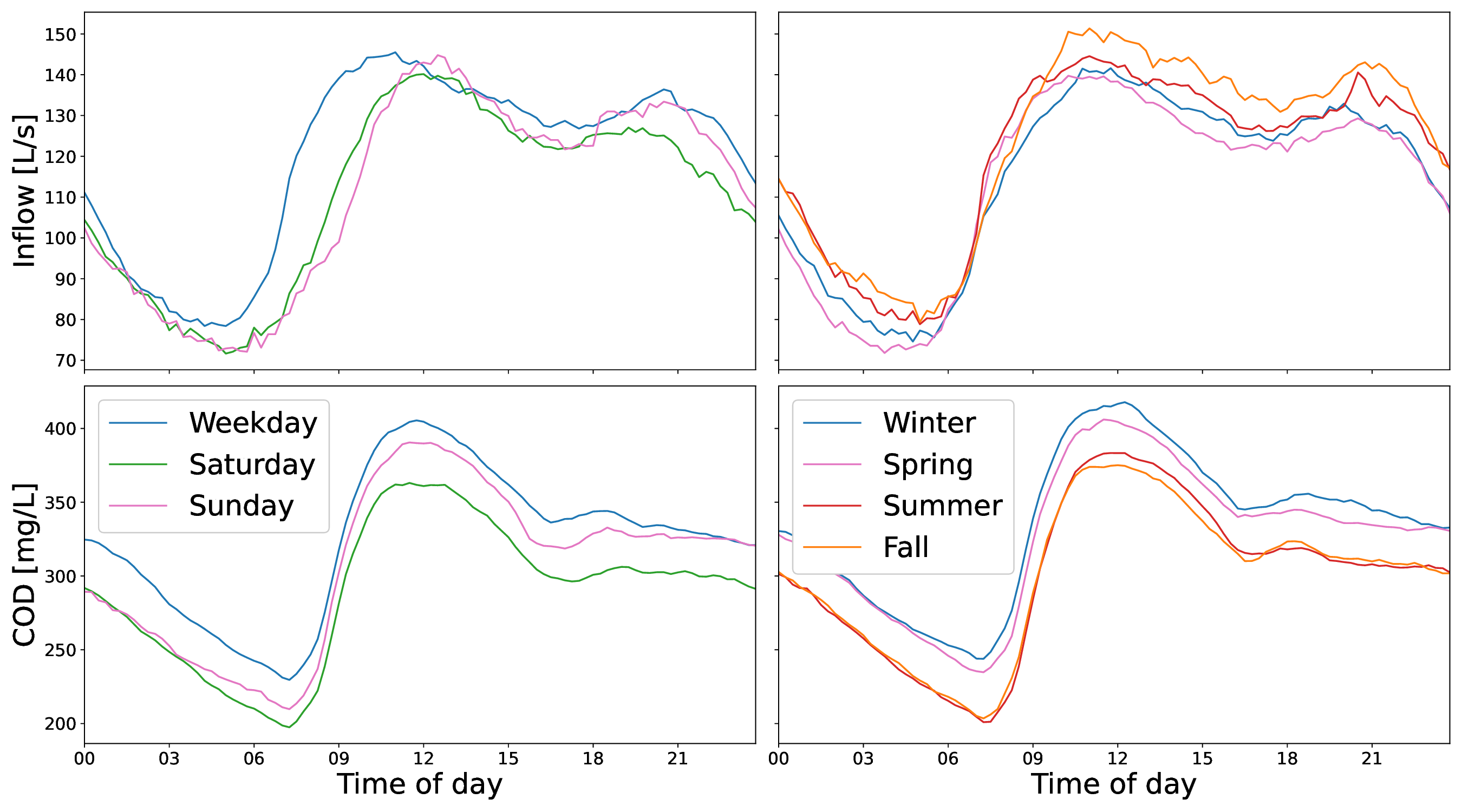}{\caption{Diurnal inflow (top) and COD (bottom) patterns by day of week (left) and annual season (right) at Plant A. The curves are constructed by computing the median over the whole data set for each of the 96 daily time steps and temporal category}\label{fig:seasonal_A}}
\end{figure}

The second addend in Equation \ref{eq:githetaisum} captures the seasonal patterns that can be observed in inflow volume and COD concentration data, see Figure \ref{fig:seasonal_A}. Indicator functions $\mathbf{1}_{d},\mathbf{1}_{w}$ classify each time step according to time of day and day of week. Specifically, the day is divided into 15-minute intervals correspon\-ding to the timestamps of the measured data, resulting in $96$ categorical values in $S_d$. Days are further classified into working days, Saturdays and Sundays, as these groups exhibit distinct  daily patterns in the data, as shown in Figure \ref{fig:seasonal_A}. Additionally, seasonal differences in inflow and COD distributions are observed in the data and are accounted for by classifying time according to the four seasons. Quadratic B-splines $\phi_a(t)$  are used to ensure smooth transitions between annual seasons \cite{ziel16}. 

\subsubsection{Probabilistic forecasting}\label{sec:probabilistic}

At each time step, the trained model predicts a probabilistic distribution belonging to the JSU family. To generate confidence intervals, we follow the approach of \cite{sonnenschein23} and draw $N$ independent sample trajectories spanning the entire forecast horizon. These trajectories are constructed via Monte Carlo simulations \cite{wasserman04} on the estimated JSU probability density function. Confidence intervals are then computed as quantiles across the $N$ sampled predictions. In \cite{sonnenschein23}, the number of samples was $N = 80$, here, due to the larger uncertainties, especially toward the end of the forecast window, a larger number of samples, $N = 500$, is necessary to ensure convergence of the sampled distribution to the theoretical JSU distribution. If the predicted confidence interval includes negative values, it is truncated at zero to ensure physical realism.

For the point forecast required for the comparison with the FFNN model, we consider at each step the median of the estimated JSU distribution. This value is also used as input for the subsequent predictions, ensuring that at each step the probability distribution is conditioned on the median of the previous steps. This approach yielded higher accuracy than using the median of the sampled curves generated for the probabilistic prediction.

\subsection{Forecast and comparison study design}\label{sec:studyDesign}

The forecasting performance of the models was evaluated on out-of-sample (test) data. 
To quantify the accuracy of predictions, we employ various scoring methods. For each time step $t$ in the length-$N$ test time series, we generate a vector $\hat{y}_t$ of predictions for the next $H$ time steps. These predictions are then compared to the true values $y_t = (y_{t,i})_{i = 1, \dots , H}$ for each forecast window using metrics such as Root Mean Squared Error $\mathrm{RMSE} = 1/(N\sqrt{H}) \sum_{t=1}^N \lVert y_t -\hat{y}_t \rVert_2$, the Mean Absolute Error $ \mathrm{MAE} = 1/(NH) \sum_{t=1}^N \lVert y_t -\hat{y}_t \rVert_1$, and the Mean Absolute Percentage Error,
 \begin{equation}\label{eq:mape}
    \mathrm{MAPE} = \frac{100}{NH} \sum_{t=1}^N \sum_{i=1}^H  \frac{\lvert y_{t,i} -\hat{y}_{t,i} \rvert}{\lvert y_{t,i} \rvert}.  
\end{equation}
 

In addition, we consider the Mean Percentage Error (MPE), defined as the MAPE without the absolute value, its sign providing insight into whether the model tends to over- or underestimate the test data. The MAPE tends to be unstable when measured values $y_t$ approach zero. To obtain a more robust relative error measure, we also consider the Median Absolute Percentage Error (MdAPE), defined by replacing the mean with the median in Equation \ref{eq:mape}. The Median Percentage Error (MdPE) is defined analogously to MPE, but using the median instead of the mean.

The scoring metrics above can also be computed for each of the $H$ time steps in the forecast horizon, resulting in a length-$H$ vector $(\mathrm{MAPE}_i)_{i = 1, \dots, H}$ where $\mathrm{MAPE}_i$ represents the mean absolute percentage error for time step $i$ of the forecast horizon. Similar length-$H$ vectors of RMSE, MdAPE, MAE, MPE and MdPE can be produced. These error vectors are used to study the evolution of prediction error over the forecasting horizon.



\subsubsection{Forecast combination}\label{sec:ensemble}
Forecast combinations belong to the family of ensemble models and combine predictions from two or more independent models to produce a new forecast that typically outperforms the individual models. As shown in \cite{wang23}, the optimal combination is often achieved simply through a weighted average of the models. Therefore, as an additional means of comparison, we trained a simple ensemble model in which, for each time step $t$, the combined forecast is given by
\begin{equation*}
    \mathrm{COMB}(t + h) = w_{1,h}\mathrm{FFNN}(t+h) + w_{2,h}\mathrm{GAMLSS}(t+h), 
\end{equation*}
where $\mathrm{FFNN}(t+h)$ and $\mathrm{GAMLSS}(t+h)$ denote the predictions of the respective model at time $t$ for the $h$-th step in the forecast window. If we impose the constraint 
\begin{equation*}
    w_{1,h} + w_{2,h} = 1,
\end{equation*}
only one set of weights needs to be estimated. Given a scoring metric computed per time step, we can estimate $H$ coefficients $w_h$ that minimize it. The value of $w_h$ then reflects the relative accuracy of one model compared to the other at step $h$. This optimization is run on test points, as it should serve as a further \textit{post-hoc} evaluation method, rather than providing a new forecasting model. 

\section{Data}
\label{sec:data}

\subsection{Inflow and COD data}\label{sec:inflow_data}
\begin{figure}[htbp]
\centering
\includegraphics[width=\textwidth]{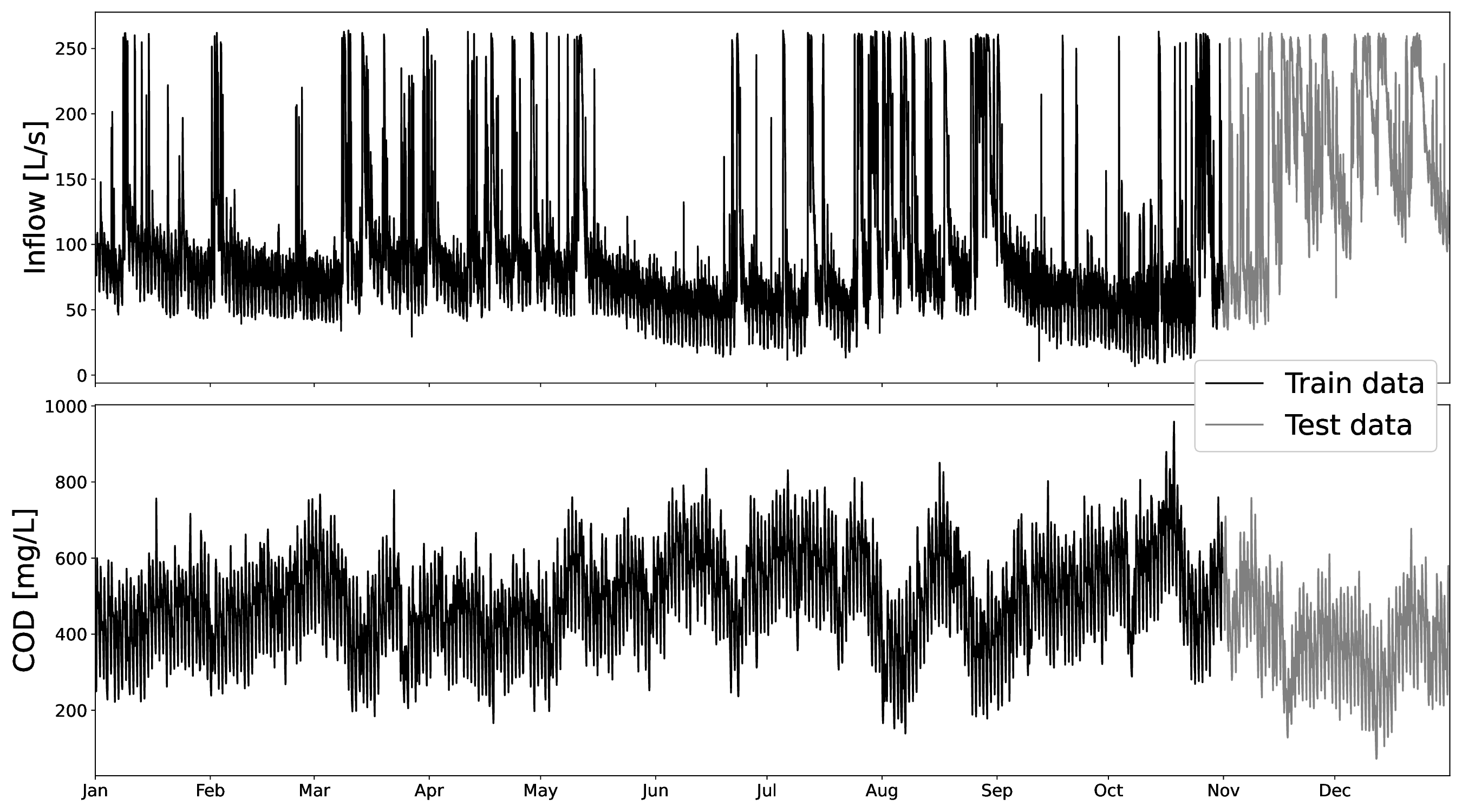}{\caption{Time series of inflow volume and COD concentration at Plant B, with the subdivision into training and test data as presented in Section \ref{sec:studyDesign}}\label{fig:B_long}}
\end{figure}

For Plant A, 22 months of consecutive data are available and are divided into a 12-month training period and a 10-month test period. This split enabled the models to learn from data covering all seasons. For Plant B, one year of consecutive measurements was available and was split into a 10-month training period and a 2-month test period. Table~\ref{tab:dataSummary} summarizes the data periods and descriptive statistics of the inflow and COD time series for both plants. The entire time series of Plant B is visualized in Figure \ref{fig:B_long}, and that  for Plant A in Figure \ref{fig:dataA}.

\begin{table}[htbp]
\centering
\caption{Time series data and descriptive statistics for inflow and COD at Plants A and B. Values are given as mean $\pm$ standard deviation.}
\label{tab:dataSummary}
\begin{tabular}{lcc}
\hline
 & Plant A & Plant B \\
\hline
Data period & \date{14-01-2023} -- \date{09-11-2024} & \date{01-01-2023} -- \date{31-12-2023} \\
Inflow $\left(\mathrm{L}/\mathrm{s}\right)$ & $153 \pm 91$ & $103 \pm 62$ \\
COD $\left(\mathrm{mg}/\mathrm{L}\right)$ & $314 \pm 72$ & $476 \pm 129$ \\
\hline
\end{tabular}
\end{table}



Inflow measurements in $\mathrm{L}/\mathrm{s}$ were available at a 15-minute frequency for both WWTPs. COD concentration data in $\mathrm{mg}/\mathrm{L}$ were originally collected weekly using 24-hour composite samples and later augmented to a 15-minute frequency for the entire period under consideration. The data augmentation process, as described in \cite{frank}, is based on the data from the Benchmark Simulation Model No. 2 (BSM2) \cite{gernaey14}, \cite{miederer25}. Outliers and faulty data points were handled using the methods outlined in \cite{frank}. For the GAMLSS model, in which hourly and daily patterns in inflow and COD profiles are critical (Equation \ref{eq:githetaisum} we addressed daylight saving time (DST) by inserting one hour of interpolated data at the start of summer and removing one hour at the end. This adjustment ensures proper alignment between summer and winter data, preventing a one-hour shift that would otherwise arise due to DST, as noted in \cite{sonnenschein23}.  Seasonal and weekly patterns in daily inflow and COD profiles are illustrated in Figure \ref{fig:seasonal_A} for Plant A, with similar patterns observed in Plant B's data, Figure \ref{fig:seasonalityB}.

\begin{figure}[H]
\centering
\includegraphics[width=1\textwidth]{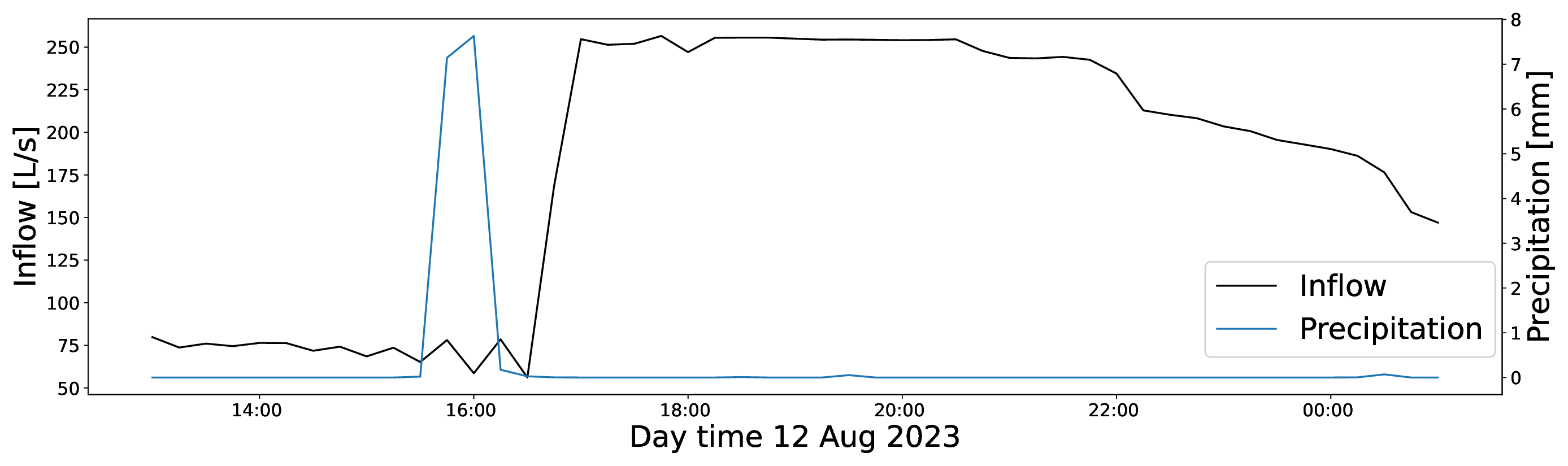}{\caption{Inflow response following an intense rain event at Plant B. Approximately one hour after the onset of precipitation, inflow increases steadily over the next hour and then remains at its maximum level for five hours before gradually decreasing}\label{fig:nonlinear}}
\end{figure}

The effect of strong rainfall events is attenuated and prolonged over time by the buffering elements in the sewer system \cite{sonnenschein23}. As a result, during intense rainfall, inflow initially increases sharply and then remains elevated even after the rainfall has ceased, before gradually decreasing. An example of this behavior is shown in Figure \ref{fig:nonlinear}, which depicts an intense rainfall event and the subsequent evolution of inflow at Plant B. A corresponding example for Plant A is shown in Figure \ref{fig:sonderbauA}.

\subsection{Precipitation data}\label{sec:precipitationData}
Precipitation data were obtained from the Historical Weather Forecasts API of Open-Meteo \cite{openmeteo}. Measured in $\mathrm{mm} = \mathrm{L}/\mathrm{m}^2$, the precipitation data include rain, snowfall and showers at a 15-minute resolution. To account for spatial variability in weather conditions across the catchment area, precipitation levels are aggregated over a grid of points automatically generated by the API over a rectangular region covering the catchment.

Precipitation data over the catchment area are generated by Open-Meteo's API using open-source weather models initialized with historical data, as described in \cite{meteopost}. Weather models for Europe are updated hourly, and for each model run, the first 15-minute four steps are considered and concatenated to produce the API's time series output \cite{openmeteo}. As a result, the data corresponding to each new model initialization closely approximate actual historical conditions, since the model is restarted and initialized with real observations. Uncertainties in the precipitation data increase over the next three time steps, and then decrease again at the fourth step, coinciding with the start of a new model run and reinitialization, as noted in \cite{meteopost}. While \cite{meteopost} notes that these historical forecasts serve as accurate approximations of actual historical data for recent years, a limitation of this setup should be acknowledged: the frequent reinitialization provides the models with more accurate weather inputs than a single 36-hour forecast available at the start of the prediction window would. The reported performance should therefore be interpreted as an upper bound on performance in a real-world forecasting setup.

\section{Results}\label{sec:results}

In Section~\ref{sec:methods}, we introduced two machine learning approaches for forecasting inflow volume and composition at WWTPs. The parameters used for tuning the FFNN with Optuna and the parameters (lags and thresholds, cf. \ref{sec:AR}) of the best-performing GAMLSS models are summarized in Tables \ref{tab:optunaparameters} and \ref{tab:parms} in the Appendix. This section reports the results of the forecast and model comparison study described in Section \ref{sec:studyDesign}. We focus on out-of-sample performance metrics, which assess the model's ability to predict unseen data, and thus provide the most realistic evaluation of their real-world application. To support readabi\-lity we present here mostly results concerning inflow volume forecasting for both WWTPs, while the corresponding results for the COD concentration forecast can be found in Appendix \ref{secA1}. Due to the augmentation process used to generate the COD time series, performance results for this variable should be interpreted as a feasibility study rather than actual validation against measurement data.

\begin{figure}[htbp]
\centering
\includegraphics[width=\textwidth, keepaspectratio]{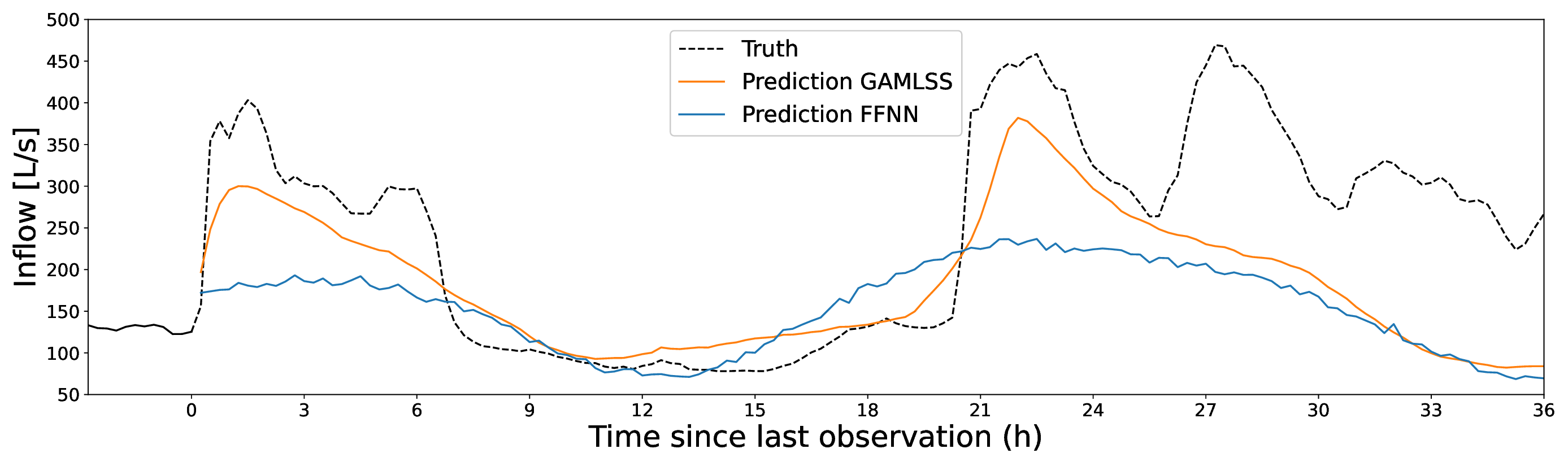}{\caption{Forecast of the inflow volume at Plant A on a test date by both models. Shortly before the start of the prediction window and for the first 24 hours repeated and intense precipitation characterized the weather}\label{fig:forecast3curves}}
\end{figure}

Figure \ref{fig:forecast3curves} illustrates a prediction by both models of the inflow volume at Plant A. The steep increase in the inflow volume observed at the beginning of the forecast horizon and after around 20 hours is due to repeated and intense precipitation. In this example, both models tend to underestimate the inflow volume, with the GAMLSS model still partially reproducing the trend in the first $24$ hours. Further examples of inflow and COD predictions for both WWTPs can be found in Figures \ref{fig:probAcsb}, \ref{fig:probBzlf} and \ref{fig:probBcsb}.

\begin{figure}
\centering
\includegraphics[width=\textwidth, keepaspectratio]{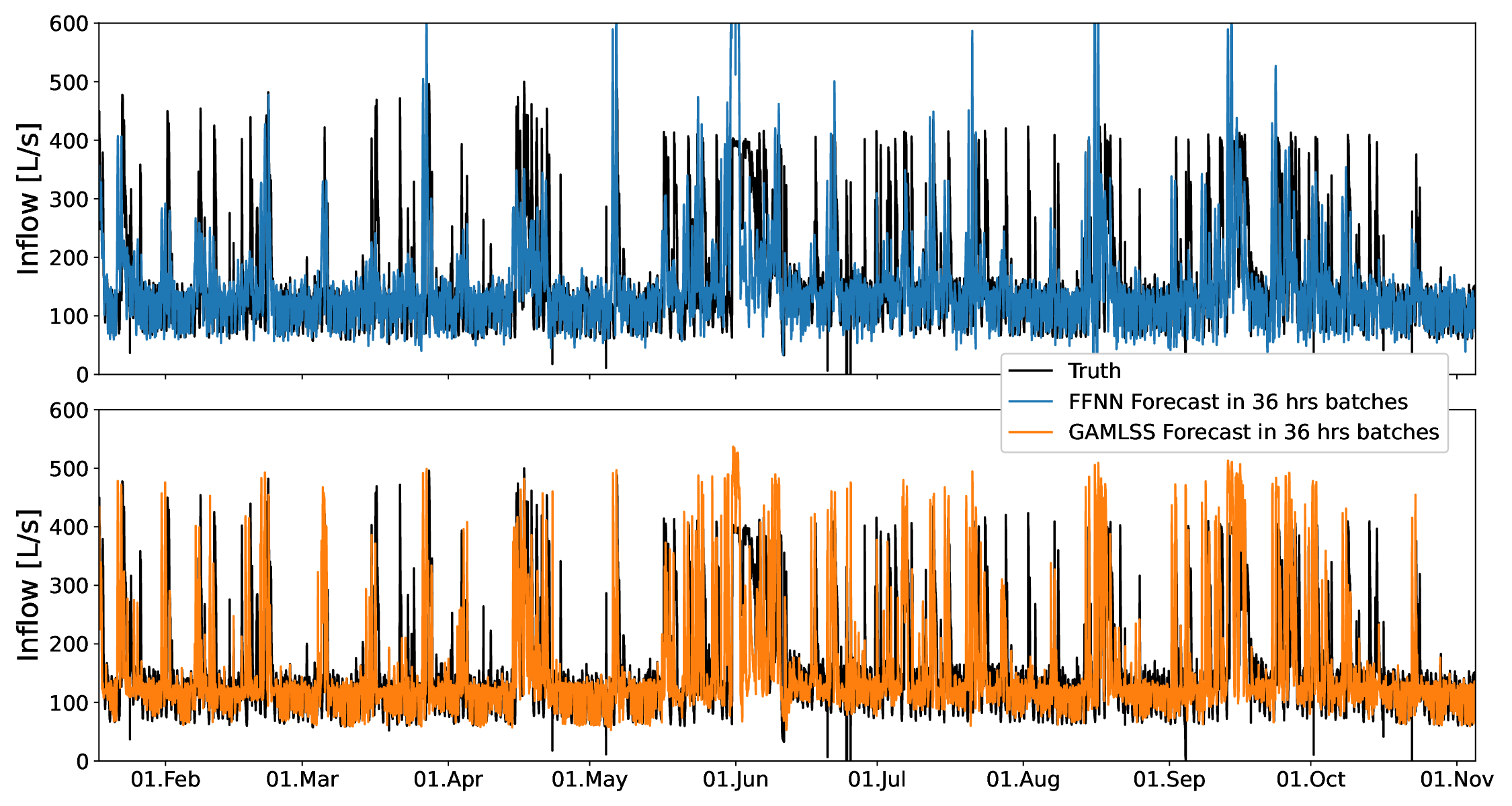}{\caption{Inflow volume forecast at Plant A for the whole test period. Predictions are issued in batches of length equal to the forecast window, so that every 36 hours a new forecast is computed}\label{fig:ABatch}}
\end{figure}

Figure \ref{fig:ABatch} presents consecutive forecasts for the inflow volume at Plant A for the whole test period. Predictions were issued in batches of length equal to the forecast window, so that every 36 hours a new forecast is computed. Analogous predictions can be found in Figures \ref{fig:batchAcsb}, \ref{fig:batchBzlf} and \ref{fig:batchBcsb}.

\begin{table}
\caption{Root mean squared error (RMSE), median absolute percentage error (MdAPE) and median percentage error (MdPE) for FFNN (F) and GAMLSS (G) model by precipitation level. }\label{tab:scoresAll}
{
\begin{tabular*}{\textwidth}{@{\extracolsep\fill}lcccccccccccc}
\toprule%
& \multicolumn{6}{@{}c@{}}{Plant A Inflow} & \multicolumn{6}{@{}c@{}}{Plant A COD} \\
 \cmidrule{2-7}\cmidrule{8-13}
 & \multicolumn{2}{@{}c@{}}{RMSE $[ \SI{}{L}/\SI{}{s} ]$} & \multicolumn{2}{@{}c@{}}{MdAPE (\%)} & \multicolumn{2}{@{}c@{}}{MdPE (\%)}  & \multicolumn{2}{@{}c@{}}{RMSE $[ \SI{}{mg}/\SI{}{L} ]$} & \multicolumn{2}{@{}c@{}}{MdAPE (\%)} & \multicolumn{2}{@{}c@{}}{MdPE (\%)} \\
\cmidrule{2-7}\cmidrule{8-13}
Prec. & F & G & F & G & F & G & F & G & F & G & F & G \\
\cmidrule{1-1} \cmidrule{2-7}\cmidrule{8-13}
All   & \textbf{76.3} & 76.5 & 14.4 & \textbf{13.3} & \textbf{-1.1}  & -2.7 & \textbf{41.7} & 55.6 & \textbf{7.7} & 11.6 & \textbf{1.3} & 8.5 \\
None  & \textbf{42.2} & 54.8 & 12.4 & \textbf{11.4} & \textbf{-0.9}  & -2.9 & \textbf{40.5} & 56.9 & \textbf{7.8} & 11.9 & \textbf{1.7} & 8.9 \\
Low   & \textbf{74.9} & 84.3 & 18.5 & \textbf{15.5} & 2.9  & \textbf{-1.6} & \textbf{38.9} & 50.9 & \textbf{7.0} & 10.3 & \textbf{-0.3} & 7.1 \\
Med.  & \textbf{98.7} & 115.9 & \textbf{25.2} & 25.4 & -4.5 & \textbf{-3.1} & \textbf{38.7} & 52.7 & \textbf{6.9} & 10.8 & \textbf{0.2} & 7.2 \\
High  & 205.2 & \textbf{145.3}& \textbf{26.3} & 30.8 & -8.8  & \textbf{-3.6} & 57.8 & \textbf{53.1} & \textbf{9.0} & 10.8 & \textbf{1.1}& 8.1 \\
\hline

\toprule
& \multicolumn{6}{@{}c@{}}{Plant B Inflow} & \multicolumn{6}{@{}c@{}}{Plant B COD} \\
\cmidrule{2-7}\cmidrule{8-13}%
& \multicolumn{2}{@{}c@{}}{RMSE $[ \SI{}{L}/\SI{}{s} ]$} & \multicolumn{2}{@{}c@{}}{MdAPE (\%)} & \multicolumn{2}{@{}c@{}}{MdPE (\%)}  & \multicolumn{2}{@{}c@{}}{RMSE $[ \SI{}{mg}/\SI{}{L} ]$} & \multicolumn{2}{@{}c@{}}{MdAPE (\%)} & \multicolumn{2}{@{}c@{}}{MdPE (\%)} \\
\cmidrule{2-7}\cmidrule{8-13}

Prec.  & F & G & F & G & F & G & F & G & F & G & F & G \\
\cmidrule{1-1}\cmidrule{2-7}\cmidrule{8-13}
All    & \textbf{53.4} & 62.0 & \textbf{22.3} & 28.9 & -17.2 & \textbf{-9.1}    & \textbf{60.3} & 87.5 & \textbf{10.1} & 15.4 & \textbf{0.2} & 14.3  \\
None   & \textbf{47.8} & 63.3 & \textbf{21.6} & 33.5 & \textbf{-18.0} & -28.1   & \textbf{60.9} & 82.3 & \textbf{9.9} & 14.2 & \textbf{1.4}   & 13.2 \\
Low    & \textbf{59.5} & 63.4 & 26.9 & \textbf{25.5} & -20.2 & \textbf{-5.8}    & \textbf{67.3} & 98.1 & \textbf{11.1} & 15.6 & \textbf{4.5}   & 14.1 \\
Med.   & \textbf{58.7} & 60.9 & 22.3 & \textbf{22.1} & -14.8 & \textbf{-0.3}    & \textbf{54.3} & 92.7 & \textbf{9.8} & 17.3 & \textbf{0.3} & 16.1 \\
High   & 58.0 & \textbf{52.6} & 20.3 & \textbf{6.9}  & -13.9 & \textbf{-3.8}      & \textbf{52.7} & 84.7 & \textbf{9.9} & 18.6 & \textbf{-5.2}  & 18.3 \\
\hline

\end{tabular*}}
\end{table}

\begin{figure}[htbp]
\centering
\includegraphics[width=\textwidth, keepaspectratio]{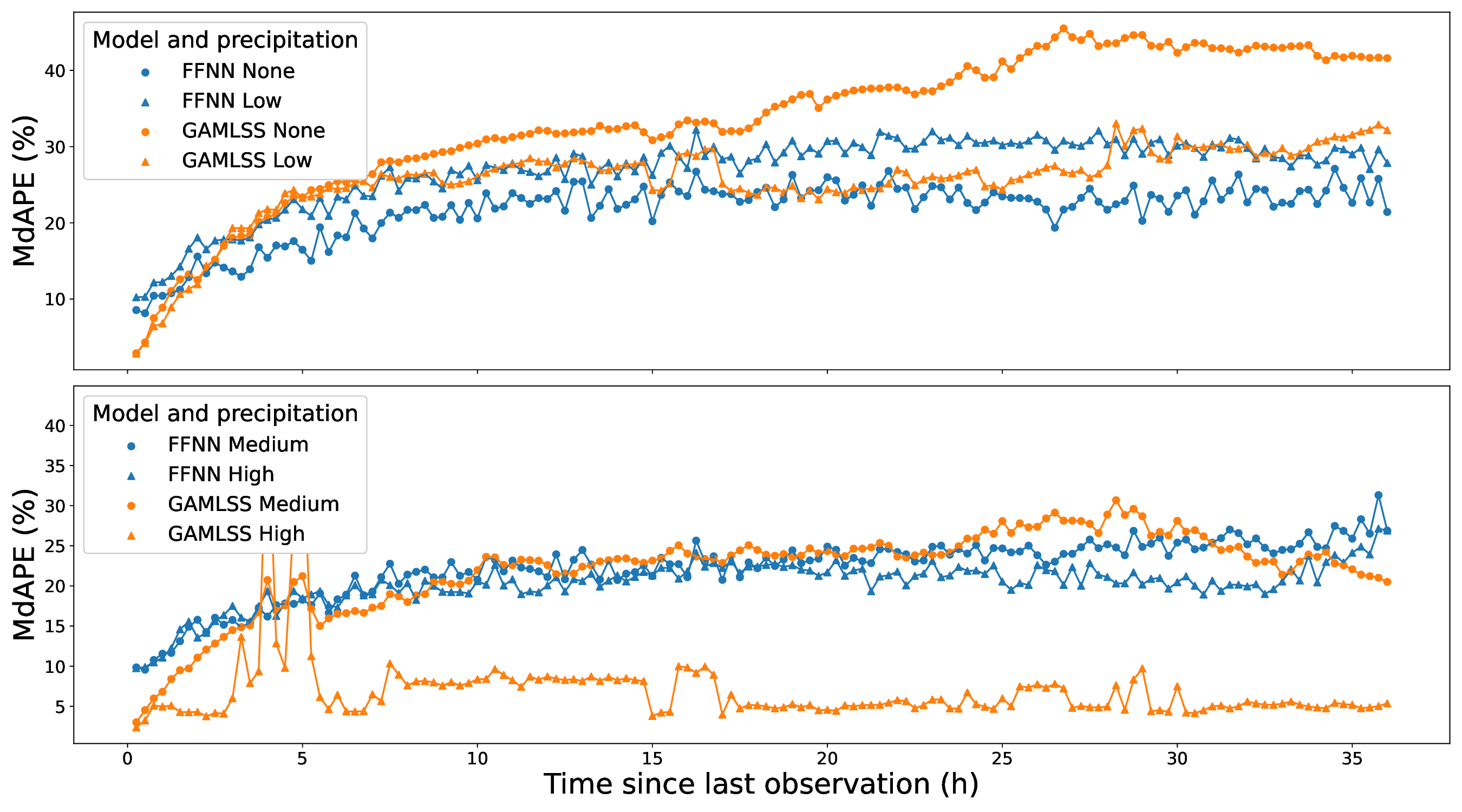}{\caption{Median absolute percentage error of the inflow volume prediction at Plant B, across the forecast window for both models and by precipitation levels}\label{fig:mapeBZlf}}
\end{figure}

Table \ref{tab:scoresAll} reports the root mean squared error (RMSE), median absolute percentage error (MdAPE) and median percentage error (MdPE) for the FFNN and GAMLSS models, respectively, across various precipitation scenarios. Data points are grouped according to the amount of precipitation in the preceding three hours.  The ``None'' group comprises data points with no precipitation during that period and accounts for $72\%$ of the test data from Plant A and $53\%$ of Plant B. The remaining data points are split into three additional groups reflecting increasing precipitation intensity: for Plant A these correspond to $11\%, 10\%$ and $7\%$ of the test period, while for Plant B, where precipitation levels in the test period were higher, they account for $18\%, 17\%$ and $12\%$, respectively. For each data point in the test period, 144 predictions, one for each time step in the forecast window, were compared with the actual observed value and the corresponding metric. The impact of heavy precipitation on accuracy is pronounced for the inflow datasets, while it does not influence the COD forecast.  For both plants, the GAMLSS predictions of the inflow volume show an advantage over the FFNN in the three hours following an intense rainfall event, see Figure \ref{fig:mapeBZlf}. Both models achieve better percentage scores on average for Plant A, where a longer time series is available than at Plant B. Moreover, during Plant B's test period, the inflow volume is markedly higher than during the training period, likely due to higher precipitation le\-vels in autumn, and the COD concentration is correspondingly lower, see Figure \ref{fig:B_long}. This difference explains the tendency of both models to underestimate inflow, and of the GAMLSS model to overestimate the COD, as reflected by the significantly non-zero MdPE. The FFNN, in particular, displays a pronounced tendency to underestimate inflow across all three precipitation categories.

\begin{figure}
\centering
\includegraphics[width=\textwidth, keepaspectratio]{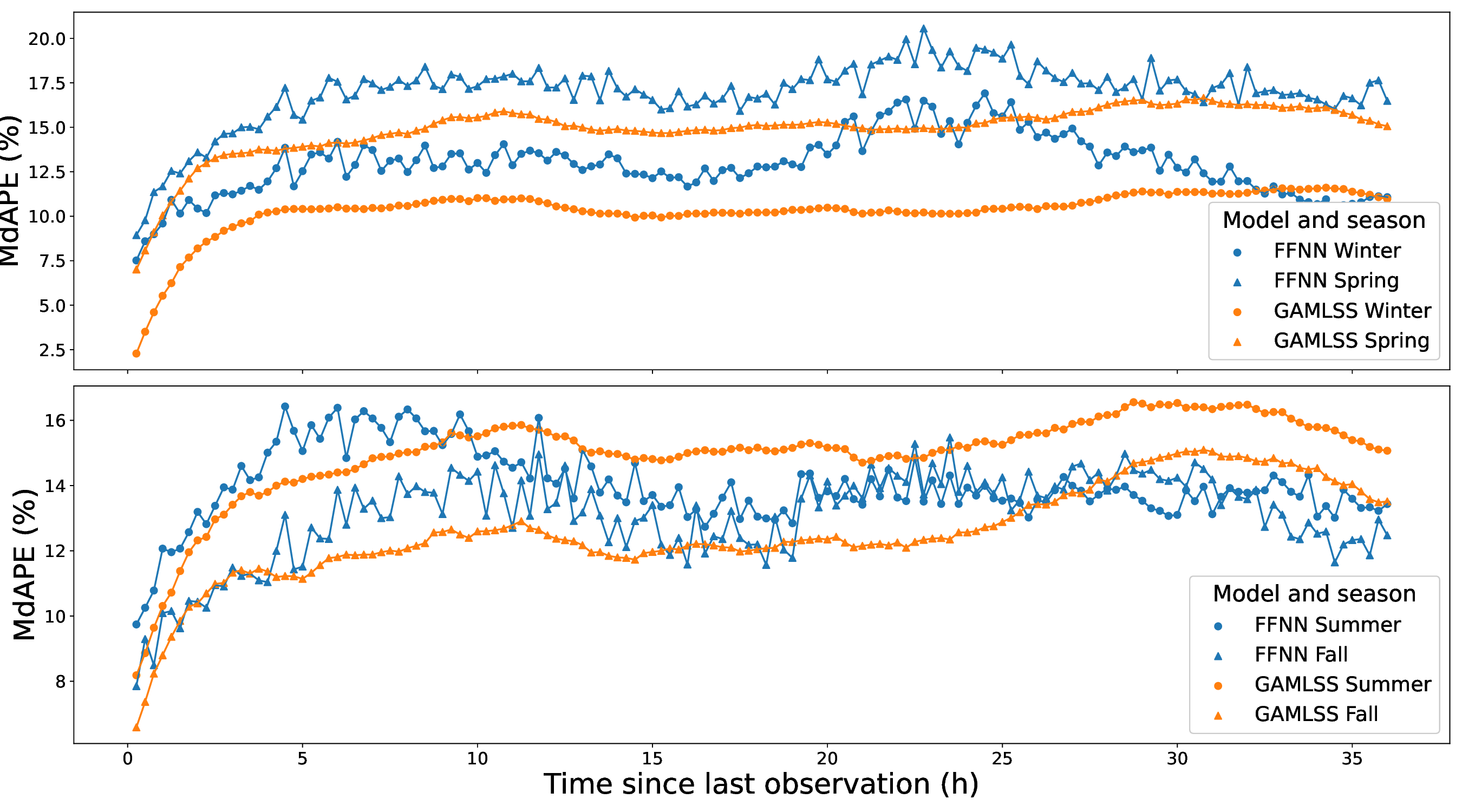}{\caption{Median absolute percentage error of the inflow volume prediction at Plant A across the forecast window for both models and by season}\label{fig:mapeACSB}}
\end{figure}
Figure \ref{fig:mapeBZlf} shows the evolution of MdAPE with respect to forecast time and by rain level of the inflow volume prediction at Plant B of both models. Similar graphs for COD and for Plant A are shown in Figures \ref{fig:rainAzlf}, \ref{fig:rainAcsb} and \ref{rainBcsb}. Figure \ref{fig:mapeACSB} presents the evolution of the MdAPE score in time and for each season of the inflow volume prediction at Plant A. Analogous seasonal comparisons for COD prediction and for Plant B are presented in Figures \ref{fig:seasonAcsb}, \ref{fig:seasonBzlf} and \ref{fig:seasonBcsb}. In general, after a brief increase, the errors stabilize over the longer term, following an approximately logarithmic growth profile. The GAMLSS model exhibits a slight advantage for short-term predictions, whereas the FFNN's error curve is less steep across the whole forecast horizon.

\begin{figure}
\centering
\includegraphics[width=\textwidth, keepaspectratio]{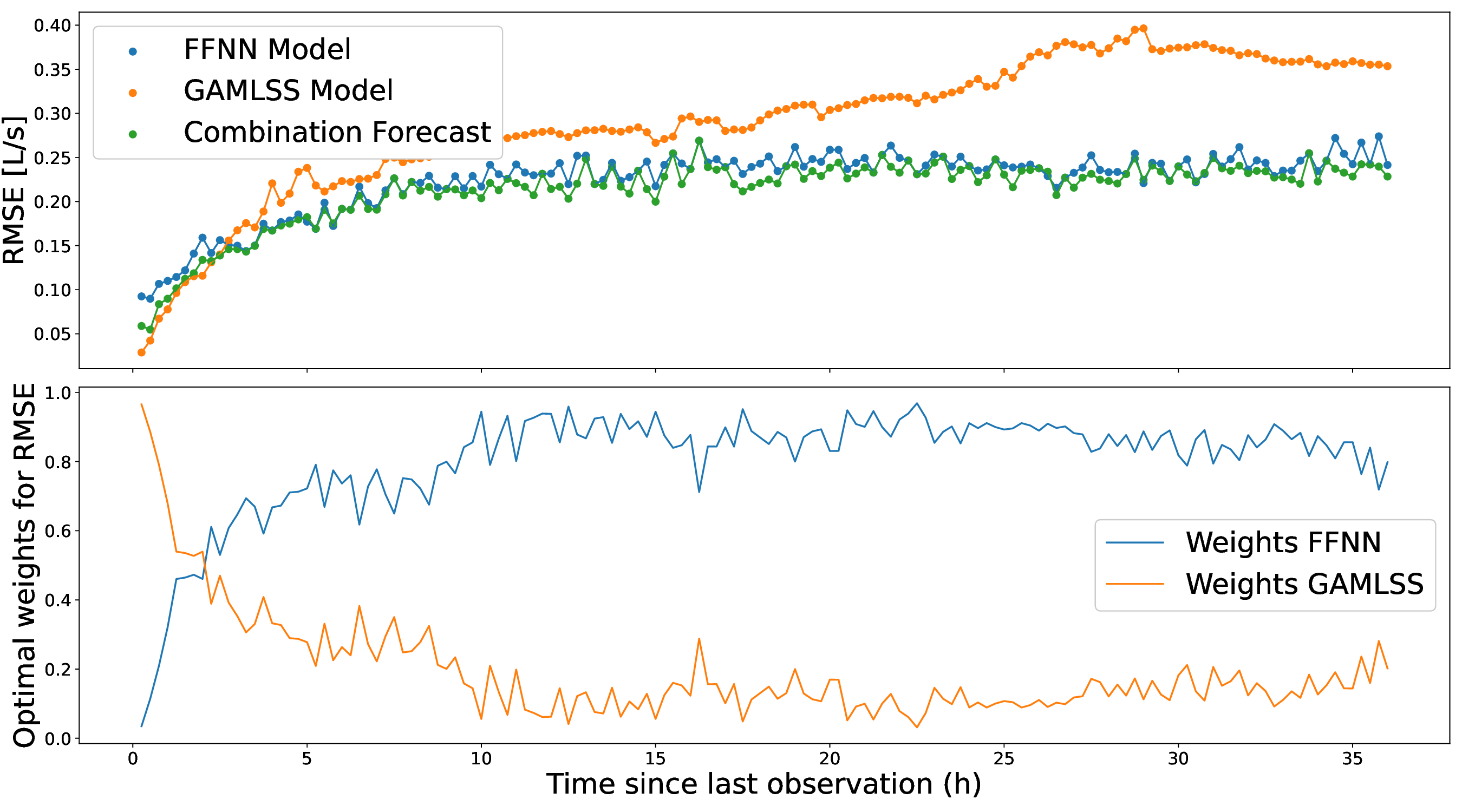}{\caption{Root mean squared error of the inflow prediction at Plant B across the forecast window for both models and the ensemble model (top) together with the estimated weights for the forecast combination (bottom) computed to minimize the RMSE of the ensemble model}\label{fig:ensemble}}
\end{figure}

Figure \ref{fig:ensemble} shows the results of the post-hoc ensemble model study. As explained in Section \ref{sec:ensemble}, the weights of a linear combination of the two models are estimated to minimize the error (measured according to one of the metrics of Section \ref{sec:studyDesign}) of the resulting combination forecast. In the top plot of the figure, the RMSE of both models and of the resulting optimal ensemble is compared, while the lower plot presents the estimated weights, where the model with the weight closer to 1 dominates the prediction. The optimal weights computed for the combined forecast show that the GAMLSS model has an advantage during the first predicted hours, while in the long term the ensemble is clearly dominated by the FFNN model.

\begin{figure}
\centering
\includegraphics[width=\textwidth, keepaspectratio]{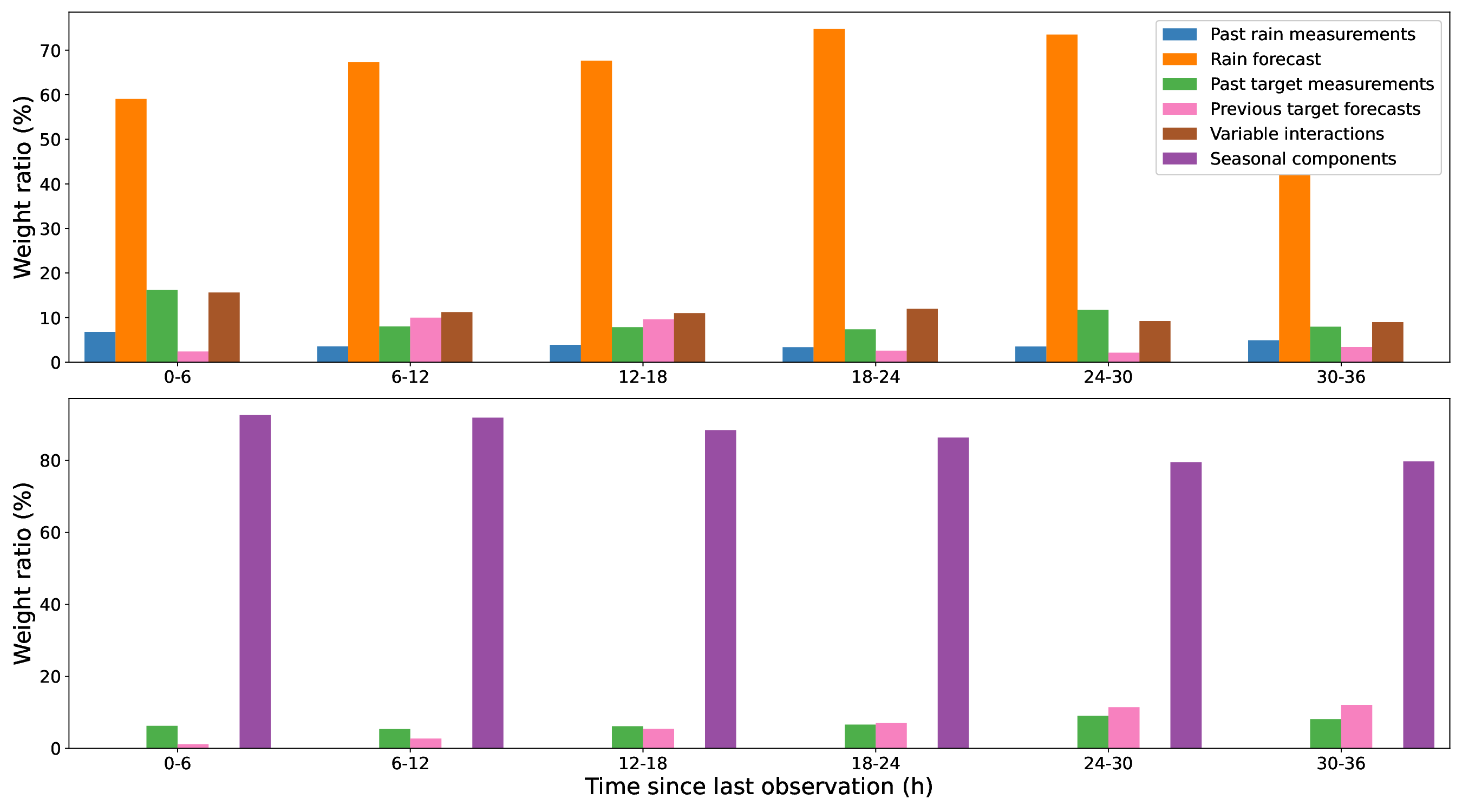}{\caption{Relative contributions of the coefficients of Equation \ref{eq:githetaisum} and the seasonal component for the GAMLSS model inflow volume prediction (top) and COD concentration (bottom) of Plant B. For each variable the absolute values of the weights are summed together over the considered forecast interval and across all lag times and thresholds. Weights referring to artificial interaction variables are summed in a cumulative variable. All weights appearing in the seasonal component of  Equation \ref{eq:githetaisum} are also summed together. We also distinguish between coefficients multiplying past measurements from those referring to weather forecasts or model forecasts of the target variable at previous time steps}\label{fig:coeff2}}
\end{figure}

The GAMLSS model can be regarded as a grey-box model since it allows one to inspect the weights $\beta$ of each summand in Equation \ref{eq:githetaisum}. As all variables are normalized prior to model fitting, their coefficients can be expressed as a percentage of the total sum of coefficients, allowing a direct comparison of their relative contributions.  Since a separate set of coefficients is estimated for each of the 144 time steps in the forecast horizon, we aggregated the time steps into 6-hour intervals to improve readability. Within each interval, we summed the coefficients pertaining to the same variable across all lag times and thresholds, thus obtaining a single weight for each variable.  Figure \ref{fig:coeff2} displays the resulting distribution of these weights for the GAMLSS model of Plant B. The counterpart for Plant A is shown in Figure \ref{fig:weightsA}. In the inflow prediction models, rain forecasts clearly dominate the weights of Equation \ref{eq:githetaisum}, while for COD rain weights are zero and the forecast is governed by the seasonal component.

\section{Critical Scenario Analysis beyond the Training Data}\label{sec:scenario}
To examine the ability of the two models to predict inflow under extreme weather conditions and explore their robustness, we consider two scenarios: one month of continuous heavy rainfall and one month with no precipitation. These prolonged weather conditions are not present in the original dataset, yet might occur in the future as a consequence of climate change \cite{ipcc21}. 
Therefore, to generate one month of predictions with a 36-hour forecast window, we used a baseline of artificially generated data for the entire month as input for each model run. This baseline was generated using Chronos2 \cite{ansari2024chronos}, the zero-shot model previously shown in Figure \ref{fig:4curves}. 
For the dry scenario, the zero-shot model was provided with the full historical time series, while the rainfall covariate was set to zero for the entire month following the end of the available data. 
For the prolonged rainfall scenario, the day with the highest 24-hour precipitation in the test period served as the final input day for Chronos2, and for the rainfall covariate, the precipitation levels during that day were repeated for the subsequent month. The resulting one-month prediction from the zero-shot model was then used as model input (in place of the test dataset) to generate forecasts from the FFNN and GAMLSS models. The objective of this analysis is both to examine the robustness of the two models, by evaluating whether their predicted values remain within physically plausible ranges, and to determine whether the predictions for the prolonged dry period align with the observed daily inflow patterns in the historical data, as a prerequisite for an extended use in scenario analysis.

\begin{figure}
\centering
\includegraphics[width=\textwidth, keepaspectratio]{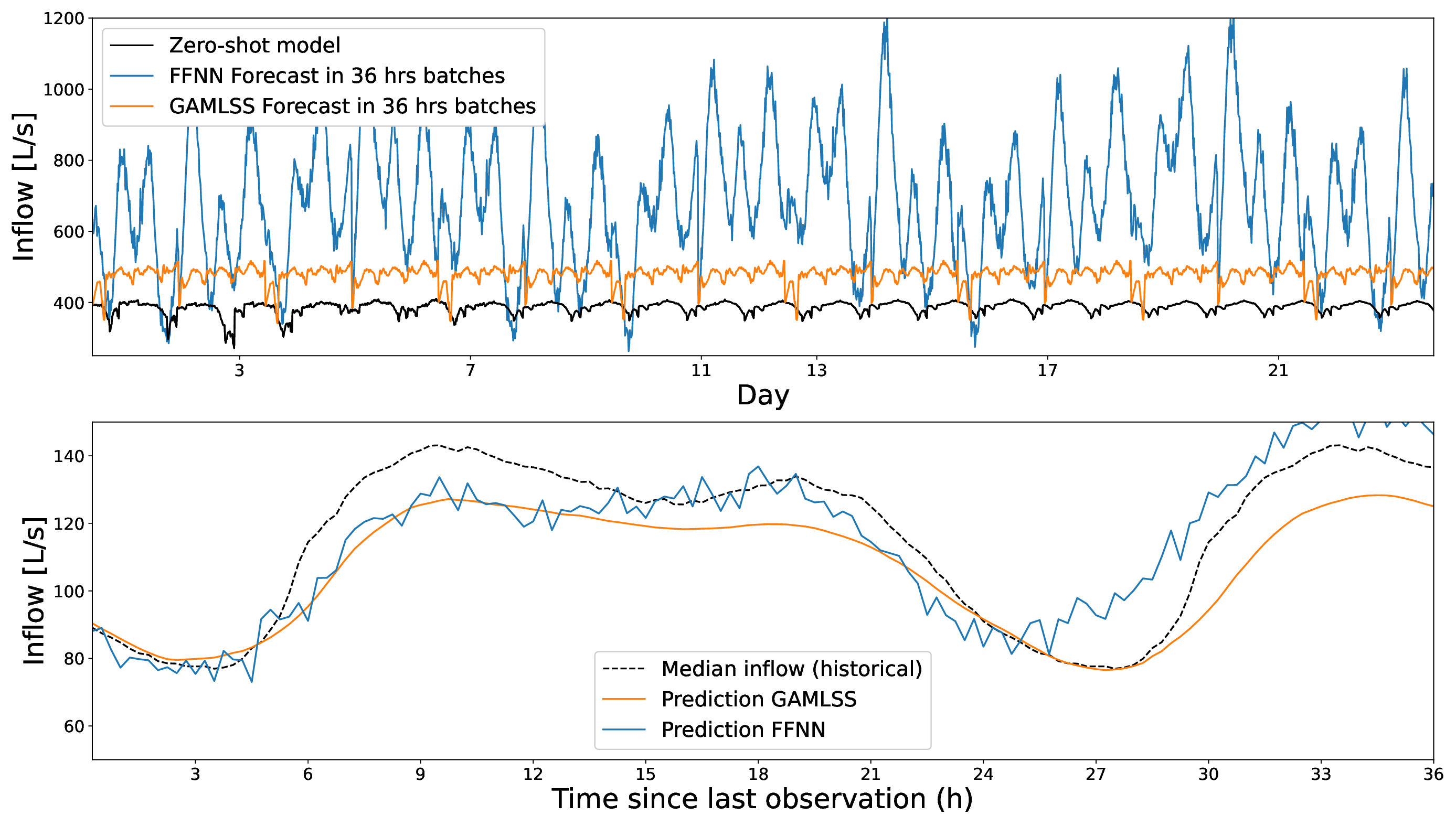}{\caption{Predictions of the inflow volume at Plant A for one month of prolonged intense rainfall (top) and for 36 hours at the end of the dry month (bottom). Predictions of the zero-shot model were generated for the whole month and used as input for each day-ahead prediction generated by the FFNN and GAMLSS model}\label{fig:scenarioA}}
\end{figure}

Figure \ref{fig:scenarioA} displays consecutive 36-hour forecasts of inflow volume at Plant A during the extended intense rainfall period, along with a single 36-hour forecast at the end of the prolonged dry period. 
For both scenarios, the FFNN and GAMLSS models produced forecasts in 36-hour batches, with the zero-shot model's prediction for the preceding 36 hours used as input for each new forecast cycle. In the dry month, one 36-hour forecast is compared to the median inflow profile, constructed as shown in Figure \ref{fig:seasonal_A}. A corresponding analysis for Plant B is displayed in Figure \ref{fig:scenarioB}.

For the prolonged rainfall scenario, both models estimate a rather high inflow volume compared to the zero-shot baseline, particularly for Plant A. In this case, the FFNN prediction exceeded the maximum inflow value observed in the original dataset ($\SI{510}{L/s}$), as shown in Figure \ref{fig:scenarioA}. More realistic estimates were produced by the GAMLSS model for Plant A, while both models yielded plausible predictions for Plant B, Figure \ref{fig:scenarioB}. This discrepancy may be attributed to the fact that the peak rainfall intensity used to simulate the prolonged rainfall month of Plant A was substantially higher than that of Plant B. Regarding the prolonged dry period, we expected the models to align with the median inflow profile derived from the historical data, which is chosen as the reference baseline for comparison. Both the FFNN and GAMLSS model, produce predictions within a physically realistic range for both WWTPs. The FFNN model closely approximated the median inflow pattern at both sites, while the GAMLSS model predicted a nearly constant inflow at Plant B. This divergence might stem from the model structure and training procedure in combination with the artificial input data used. For Plant B, toward the end of the forecast window, the GAMLSS model places at least as much weight on previous model predictions over past inflow values, see Figure \ref{fig:coeff2}. In contrast, for Plant A, the model assigns greater importance to historical inflow observations than to prior predictions, see Figure  \ref{fig:weightsA}. 

\section{Probabilistic Forecasts and Coverage Analysis}\label{sec:probabilisticAnalysis}

\begin{figure}
\centering
\includegraphics[width=\textwidth, keepaspectratio]{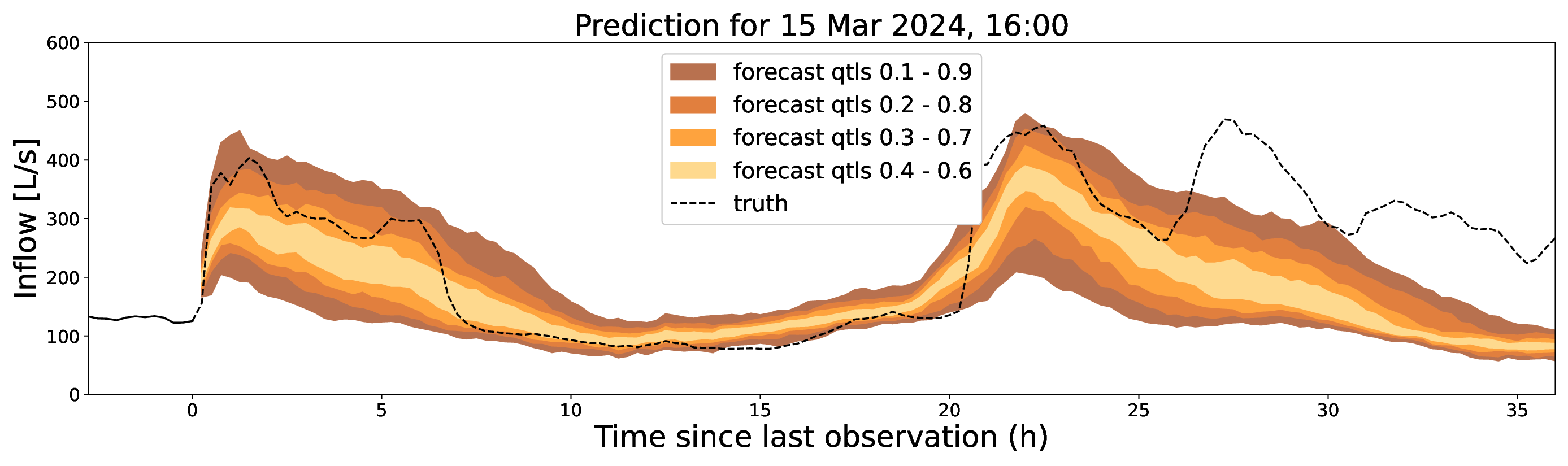}{\caption{Probabilistic forecast of inflow volume at Plant A on a test date}\label{fig:probabilistic_A}}
\end{figure}

As explained in Section \ref{sec:probabilistic}, the GAMLSS model estimates at each predicted time step the defi\-ning parameters of a JSU probability distribution, which are then used to generate confidence intervals around the forecast in the form of quantiles. Figure \ref{fig:probabilistic_A} shows the GAMLSS probabilistic prediction of the inflow volume at Plant A for the same forecast horizon as in Figure \ref{fig:forecast3curves}.

\begin{figure}
\centering
\includegraphics[width=\textwidth, keepaspectratio]{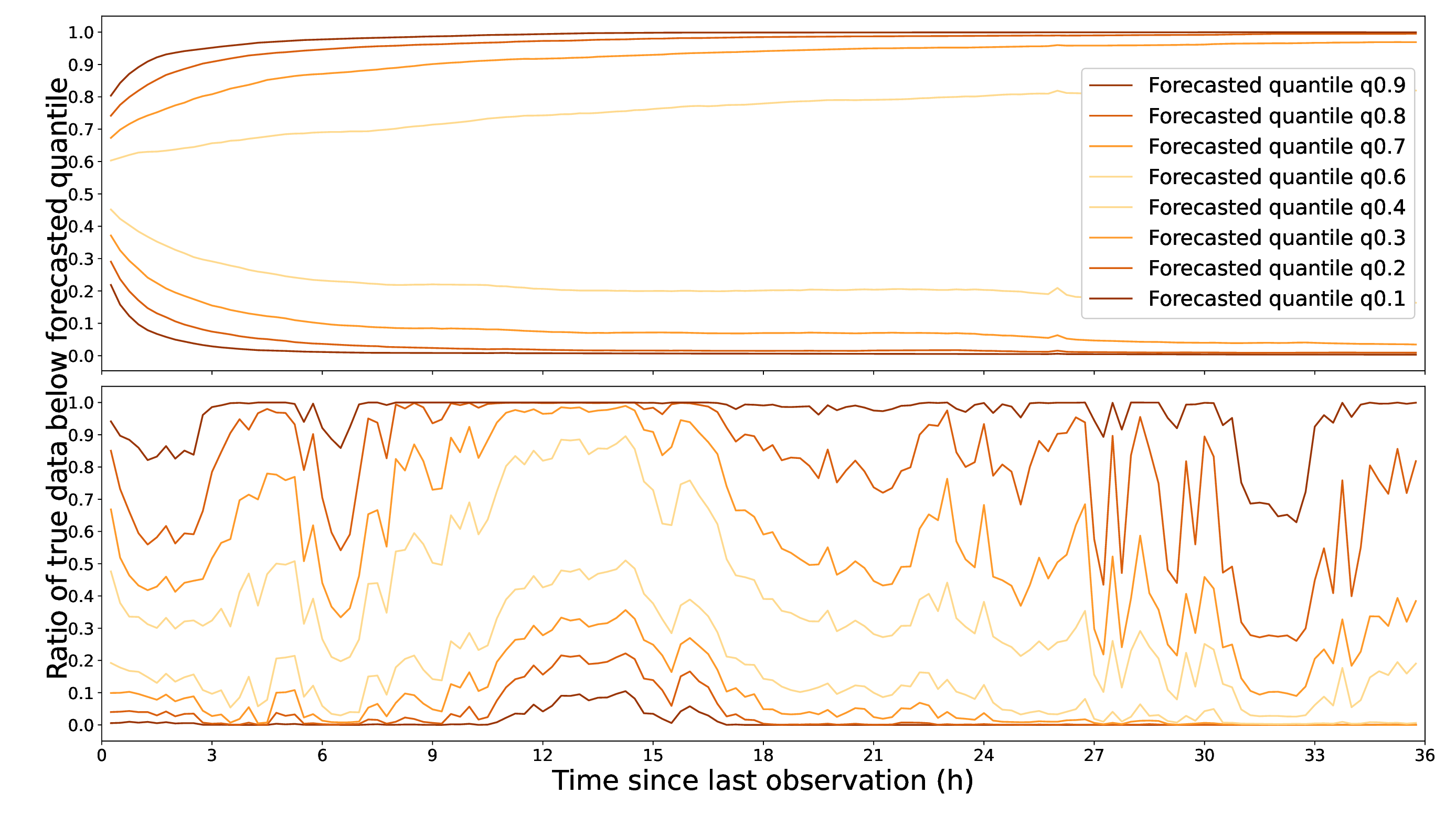}{\caption{Ratio of true data below each forecast quantile of the inflow prediction for Plant A (top) and Plant B (bottom)}\label{fig:quantiles}}
\end{figure}

To assess the accuracy of the probabilistic forecasts generated by the GAMLSS model, we employ a coverage analysis: for each forecast quantile $q$, we compute at each time step in the prediction window the ratio of true values lying below $q$. The results of this analysis are shown for both inflow models in Figure \ref{fig:quantiles}. For an ideal model that forecasts the probability distirbution perfectly, the ratio of true values lying below a quantile, e.g.
$q_{0.1}$, would equal its nominal probability  (10\% in this example). 
In other words, the counterpart of Figure \ref{fig:quantiles} for such an ideal model would show, for each forecast quantile, a horizontal line at the height of the corresponding probability. In our analysis, the probabilistic inflow prediction for Plant A appears rather conservative, as its confidence intervals are wider than the prescribed quantile levels. Especially towards the end of the prediction window, both the $10\%$--$90\%$ and the $20\%$--$80\%$ intervals include almost all observed points, well above the prescribed 80\% and 60\%, respectively. The predicted coverage ratios for Plant B are less regular, probably due to the shorter test interval, and the ratio of data lying below the predicted quantiles often deviates from the nominal probability. For example, the proportion of data points below the forecast's first decile is mostly 0\% and hence far from the prescribed 10\%. Overall, the upper quantiles (60--90\%) are more accurate than the lower ones, which could be due to the higher instability associated with estimating the JSU kurtosis parameter $\delta$, as already observed by \cite{sonnenschein23}. To obtain a stable uncertainty estimate also in such challenging scenarios and across the long forecast horizon, an adjustment of the training procedure might be necessary.

\section{Conclusion}\label{sec:discussion}

We implemented and evaluated two machine learning approaches for forecasting inflow and COD at two WWTPs, incorporating precipitation levels and weather forecasts as external variables. Specifically, we examined the feasibility of day-ahead (36 hours) predictions for inflow volume and COD using a black-box FFNN and a grey-box GAMLSS model. We then compared the forecasting performance of the two models across a range of evaluation metrics.

Overall, day-ahead forecasting of both inflow volume and COD is feasible, with errors particularly small ($\le 10 \%$) during the first few hours. Due to the augmentation process underlying the generation of the COD time series, performance results for this variable should be interpreted in the context of a feasibility study rather than actual validation against measurement data. Overall, the GAMLSS model exhibits an advantage in the first predicted time steps, whereas the FFNN's errors are more homogeneous across the forecast horizon. These observations are corroborated by the optimal weights computed for the combined forecast, Figure \ref{fig:ensemble}. This difference likely stems from the way each model generates predictions. The FFNN model predicts all time steps in the forecast window simultaneously and independently of each other, so that each time step receives the same input data, while the GAMLSS model incorporates its own predictions as input for subsequent steps. Consequently, GAMLSS deli\-vers more accurate predictions at the beginning of the horizon, while error propagation in later steps explains the sharper increase in error. 

Heavy precipitation levels do not influence the accuracy of the COD forecast, while they clearly impact the performance of the inflow prediction, see Table \ref{tab:scoresAll}. This discrepancy can be traced to the data augmentation procedure used to generate the COD time series from the weekly measurements, as explained in Section \ref{sec:inflow_data}. Since weather variables are not incorporated in the augmentation, precipitation exerts little or no influence on the COD time series. This is also reflected in the fact that the coefficients trained by the GAMLSS model for COD are zero for precipitation measurements and weather forecasts, see Figure \ref{fig:coeff2}. The larger errors observed for the inflow forecasts after rain events in both models might be due to the presence of buffering tanks along the sewer network. By dampening the effect of rainfall but also prolonging it over time, they can introduce non-linear relations between precipitation and inflow. The strong differences observed between the errors of the predictions for high precipitation at Plant A and Plant B (see Table \ref{tab:scoresAll} could be due to different structures in their buffering systems. For both plants, GAMLSS predictions are more accurate than FFNN in the three hours following an intense rainfall event. This likely stems from the explicit inclusion of artificial interaction variables in the GAMLSS model, see Section \ref{sec:AR}, which capture the non-linear response of the inflow to an intense rainfall event. These variables carry almost as much weight in the GAMLSS models as past measurements of the target variable, see Figures \ref{fig:coeff2} and \ref{fig:weightsA}, highlighting their importance in describing post-rainfall dynamics.

A limitation of the present setup is that the frequent reinitialization of the weather model described in Section \ref{sec:precipitationData} supplies the models with weather inputs that are more accurate than a single 36-hour forecast available at the start of the prediction window. The results should therefore be interpreted as an upper bound on what could be achieved with a single, uncorrected weather forecast.

For both plants, the COD forecasts are consistently more accurate than the inflow volume predictions. Moreover, the chosen GAMLSS model for COD, which was selected with respect to the Bayesian Information Criterion, requires fewer parameters than the model for inflow. This might again be traced to the data-augmentation process underlying the COD time series, which may reduce noise with respect to actual measurements, see also the smoothness of the median COD curves in Figure \ref{fig:seasonal_A}. The FFNN attains better accuracy for the COD predictions than the GAMLSS model at both plants. On the other hand, its prediction curves are less smooth for each target variable, see for example Figures \ref{fig:forecast3curves}, \ref{fig:probAcsb}, \ref{fig:probBzlf}, \ref{fig:probBcsb}, suggesting a general tendency of this model to overfit. A summary of the comparison between the two models is presented in Table \ref{tab:compare}.

\begin{table}[htbp]
	\caption{Summary of the comparison between the FFNN and GAMLSS models}\label{tab:compare}
{	\begin{tabular}{@{}l|c|c@{}} 
		 & \textbf{FFNN} & \textbf{GAMLSS}    \\
		\hline
		 \textbf{Error over time} & \vtop{\hbox{\strut Slower error progression, }\hbox{\strut better long-term performance}}   & \vtop{\hbox{\strut Steeper error increase,}\hbox{\strut better short-term accuracy }}   \\ \hline
		 
		 \textbf{Temporal patterns} & \vtop{\hbox{\strut Reproduces daily patterns }\hbox{\strut very well }}
		 & \vtop{\hbox{\strut Reproduces daily patterns }\hbox{\strut reasonably well }} \\ \hline
		 
		\textbf{Effect of precipitation} & Less reliable under heavy rainfall & \vtop{\hbox{\strut Effectively models non-linear  }\hbox{\strut rainfall-inflow relationships}}      \\ \hline
		
		\textbf{Training data requirements} & \vtop{\hbox{\strut More flexible, prone }\hbox{\strut to slight overfitting}}   & \vtop{\hbox{\strut Requires larger datasets }\hbox{\strut for stable estimation}}   \\ \hline
		
		 \textbf{Transparency} & Fully black-box  & High interpretability    \\ \hline
		 
		 \textbf{Uncertainty quantification} & No inherent uncertainty estimation & Full probabilistic modeling \\ \hline
		 
	     \textbf{Total training time} & $\le \SI{6}{hr}$ & $\sim \SI{3}{days}$   \\
		\hline
		
	   \textbf{Inference time per forecast} & $\le \SI{1}{s}$ & $ \le \SI{1}{s}$   \\
		\hline
		\textbf{Scenario Analysis} & \vtop{\hbox{\strut Good approximation of daily}\hbox{\strut pattern in dry scenario}}   & \vtop{\hbox{\strut Physically-plausible prediction }\hbox{\strut for prolonged rain scenario}}   \\ \hline	
	\end{tabular}}
\end{table}

In general, the predictions generated by the FFNN model show that temporal patterns like daily fluctuations are estimated quite well. If there are deviations from these patterns, for example, by preci\-pitation events, the FFNN model is often not able to make a reliable prediction. A possible reason for this is that the proportion of such events in the training data is considerably smaller than the proportion of dry weather periods. Therefore, to improve forecasts of precipitation events, an adjusted training procedure could be applied, for example by increasing the number of rainfall events via synthetic data generation.

In this work we demonstrate that GAMLSS models can reliably forecast both inflow and COD over a considerably longer forecast horizon than the one examined in the first application of GAMLSS to wastewater treatment \cite{sonnenschein23}. In contrast to the referenced work \cite{sonnenschein23}, in which measurements from four stations along the sewer network were incorporated into the model, our study does not incorporate any information about the sewer network. 
Combined with the longer prediction horizon, this lack of network data could explain why a longer lookback period than the $1.5$ hours used in \cite{sonnenschein23} was required. The analysis of the weight distribution, see Figures \ref{fig:coeff2} and \ref{fig:weightsA}, reveals different drivers in the GAMLSS model for the two targets. For inflow forecasting, precipitation measurements and weather forecasts play a dominant role at all time steps. Moreover, past inflow measurements usually weigh more than previous model forecasts, which limits the error propagation. The autoregressive component of Equation \ref{eq:githetaisum} appears to be the dominant contri\-butor, while the  coefficients of the seasonal component are not significantly above zero. Conversely, in the COD model, the weights are dominated by the seasonal component of Equation \ref{eq:githetaisum}. Past COD measurements play a role throughout, and towards the end of the prediction horizon, earlier COD forecasts also contribute, while precipitation measurements or forecasts do not appear.

In conclusion, our study demonstrates the feasibility of day-ahead prediction of inflow and COD with both black-box FFNN and grey-box GAMLSS. The FFNN offers greater flexibility and captures the non-linear patterns inherent in the COD data generation more effectively, although this flexibility can sometimes result in overfitting. The GAMLSS model excels under higher precipitation conditions and for short-term forecasts, but it requires a larger training dataset to achieve accurate prediction. Moreover, GAMLSS provides probabilistic forecasts, which can aid practitioners in complex decision-making, and its trained coefficients are directly interpretable, enhancing model transparency. 

Further research directions should explore training and testing the two models on longer time series and on richer datasets involving more variables. In particular, it would be interesting to integrate measurement data from the sewer network and to compare the two approaches on a larger scale. In the present study, we also employed a very simple ensemble model, which already suggests that combining the two forecasts has the potential to improve accuracy. Future studies could investigate more complex ways to combine the two forecasts, such as assigning different weights depending on the precipitation level, or training a random forest on them. 

\paragraph{Acknowledgments}
We are thankful to the operators of the two wastewater treatment plants for providing us with the data. The authors are members of the projects \emph{iEFlex} (grant 03EI5489) and \emph{KLÄFFIZIENTER} (grant 03EI5477A), both funded by the German Federal Ministry for Economic Affairs and Energy (BMWE). This work arose from the collaboration between the teams of the two projects and is not a deliverable of either project.

\paragraph{Data Availability Statement}
The data used in this study are subject to confidentiality agreements with the wastewater treatment plant operators and are therefore not publicly available. 

\paragraph{Author Contributions}
Conceptualization: S.T., C.H., M.M., M.D.; Data curation: C.H., L.F.; Formal analysis: S.T., C.H.; Funding acquisition: N.E, A.P., M.D.; Investigation: S.T., C.H.; Methodology: S.T., C.H., L.F., M.M., M.D.; Project administration: N.E., A.P., M.D.; Software: S.T., C.H., M.M.; Supervision: N.E., A.P., M.D.; Visualization: S.T.; Writing, original draft: S.T. (lead), C.H. (supporting); Writing, review and editing: S.T., C.H., M.M., N.E., A.P., M.D..
All authors approved the final submitted draft.


\begin{appendix}

\section{Supplementary Figures}\label{secA1}

\begin{figure}[ht]
\includegraphics[width=\textwidth]{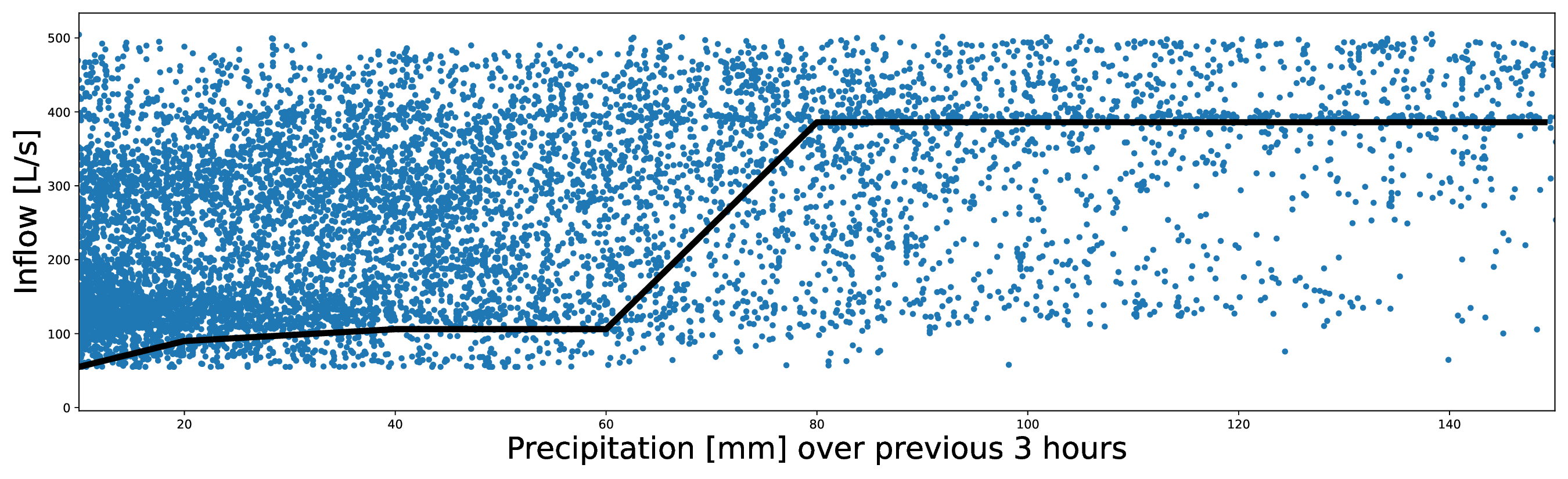}
{\caption{Example of the role of thresholds in Equation \ref{eq:githetaisum}. The domain interval of the variable representing cumulative precipitation has been  divided into four equi-spaced intervals $[0,20)$, $[20,40)$, $[40,60)$, $[60,80)$ and the additional open interval $[80, + \infty)$. For each interval, a slope is chosen to best approximate the relation with the inflow}\label{fig:thresholds}}
\end{figure}


\begin{figure}[htbp]
\centering
\includegraphics[width=\textwidth]{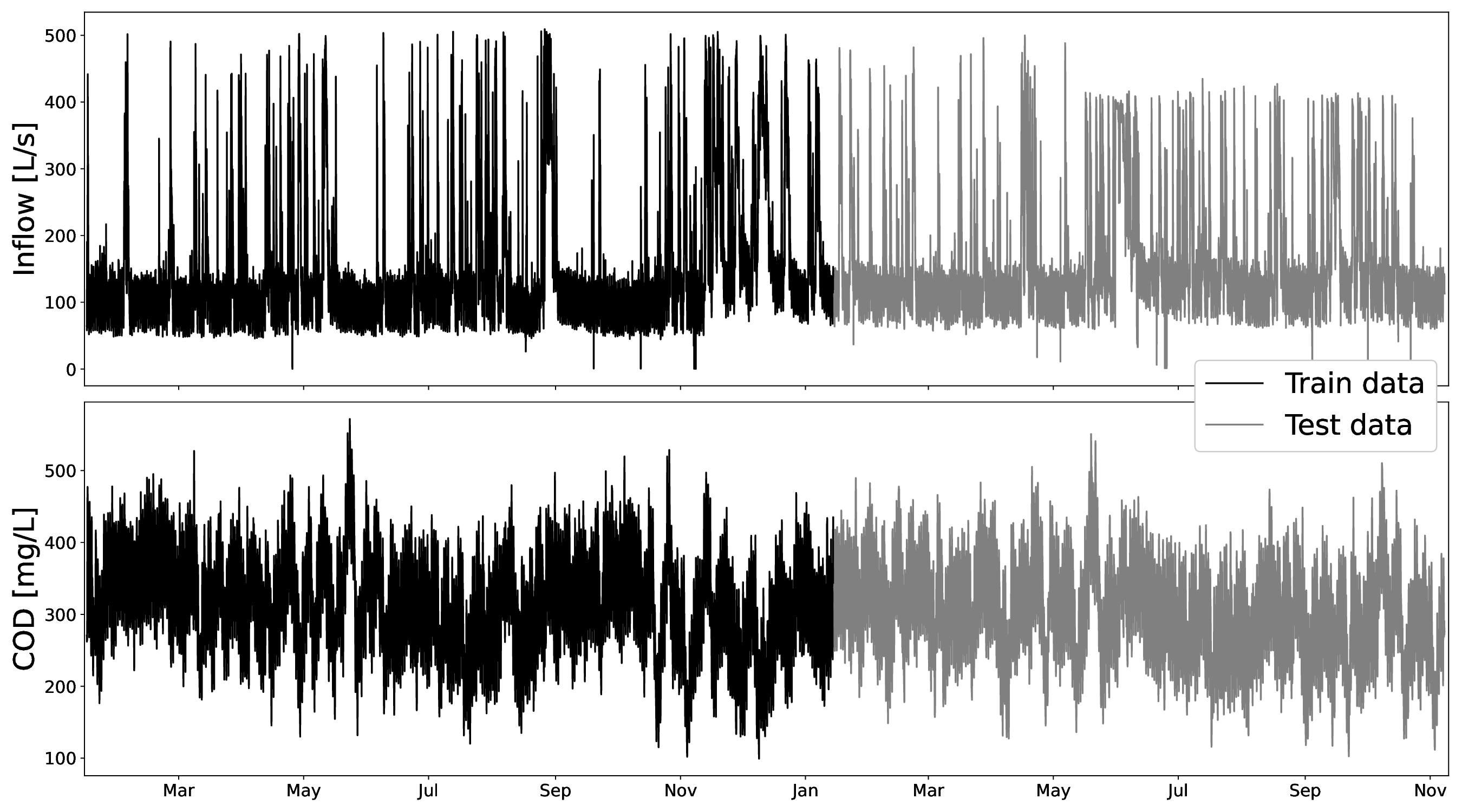}{\caption{Time series of inflow volume and COD concentration data from Plant A, with the subdivision into training and test data as presented in the main body}\label{fig:dataA}}
\end{figure}


\begin{figure}
\centering
\includegraphics[width=1\textwidth]{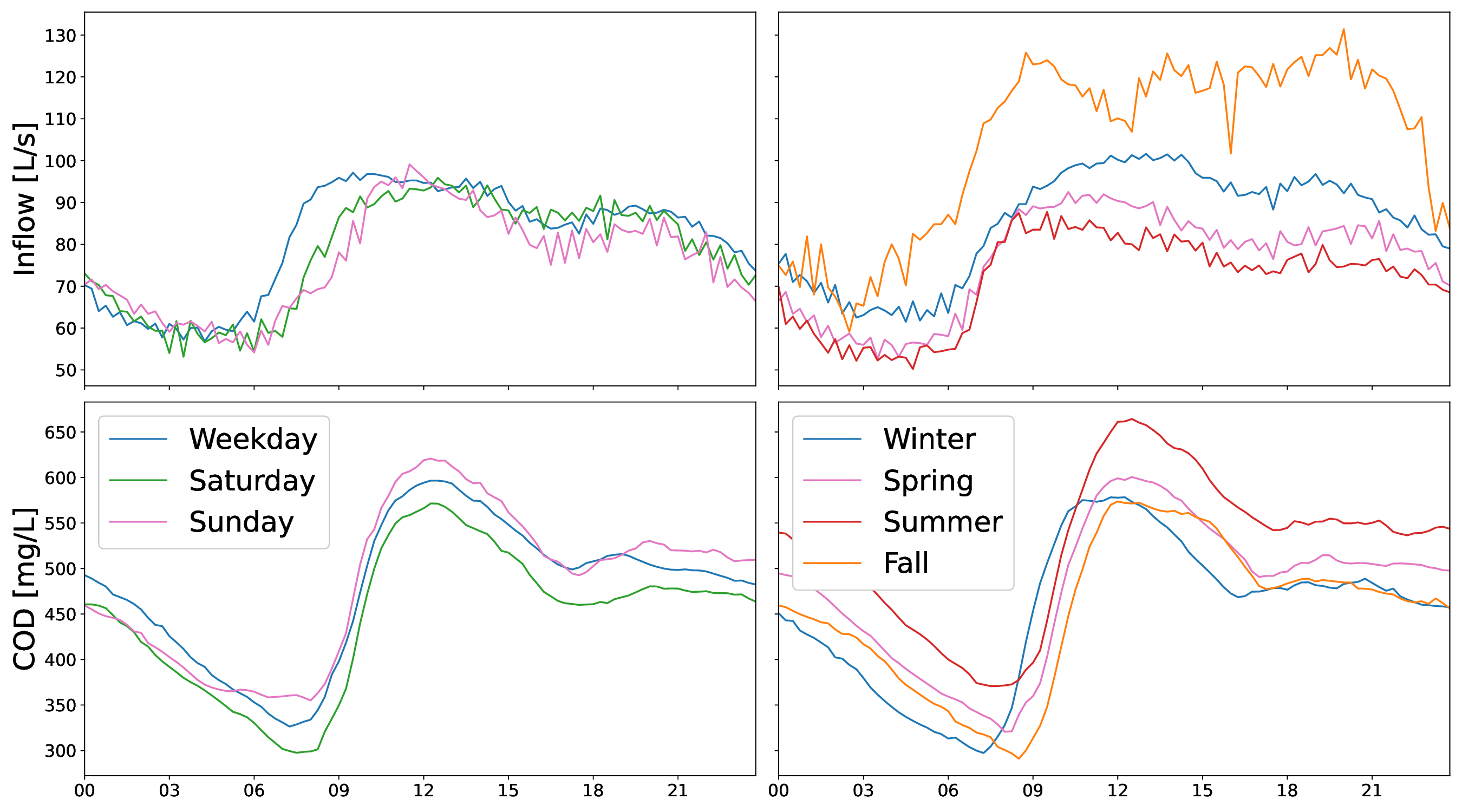}{\caption{Diurnal inflow (top) and COD (bottom) patterns by day of week (left) and annual season (right) at Plant B. The curves are constructed by computing the median over the whole data set for each of the 96 daily time steps and temporal category}\label{fig:seasonalityB}}
\end{figure}


\begin{figure}[htbp]
\centering
\includegraphics[width=1\textwidth]{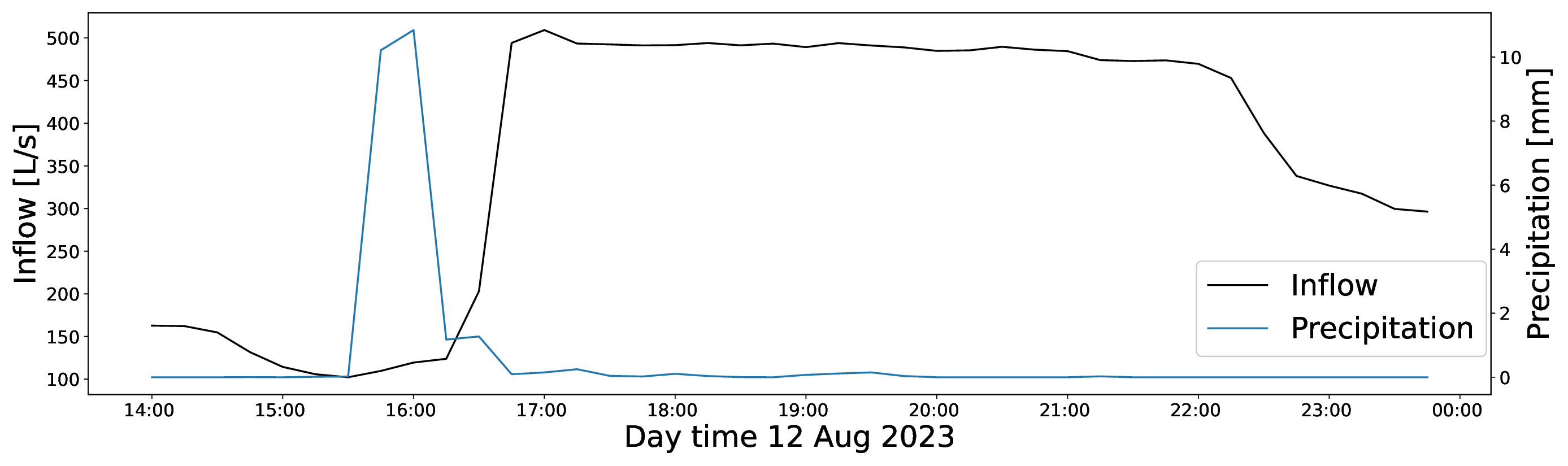}{\caption{Inflow response following an intense rain event at Plant A. Approximately half an hour after the onset of precipitation, inflow increases steadily over the next hour and then remains at its maximum level for five hours before decreasing}\label{fig:sonderbauA}}
\end{figure}


\begin{figure}
\centering
\includegraphics[width=\textwidth, keepaspectratio]{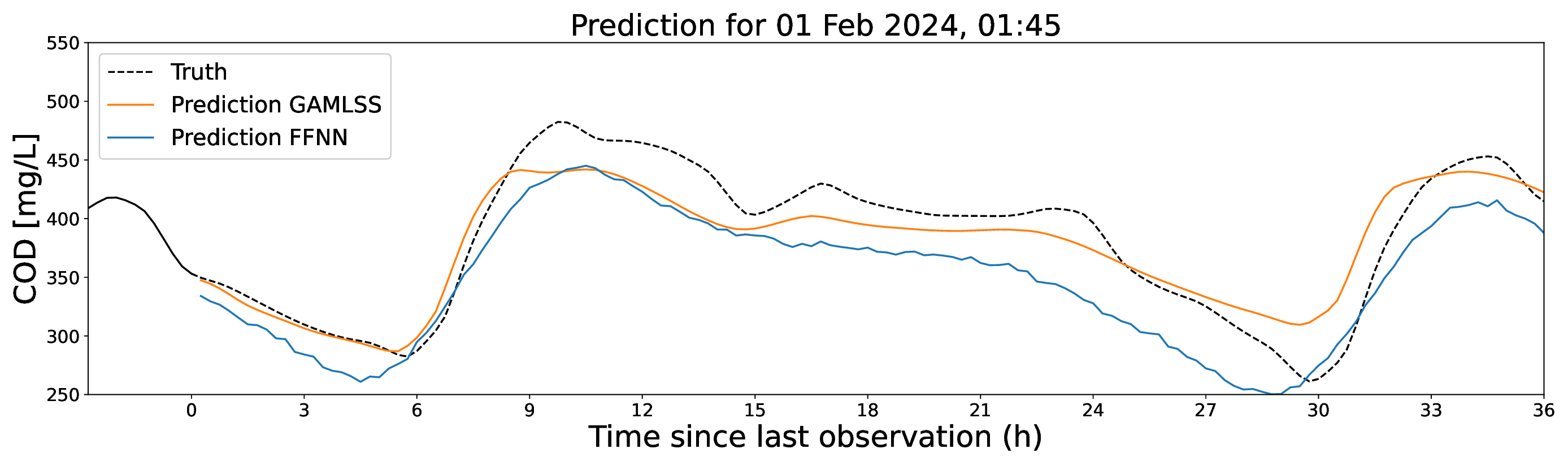}{\caption{Forecast of the COD concentration at Plant A on a test date by both models}\label{fig:probAcsb}}
\end{figure}

\begin{figure}[htbp]
\centering
\includegraphics[width=\textwidth, keepaspectratio]{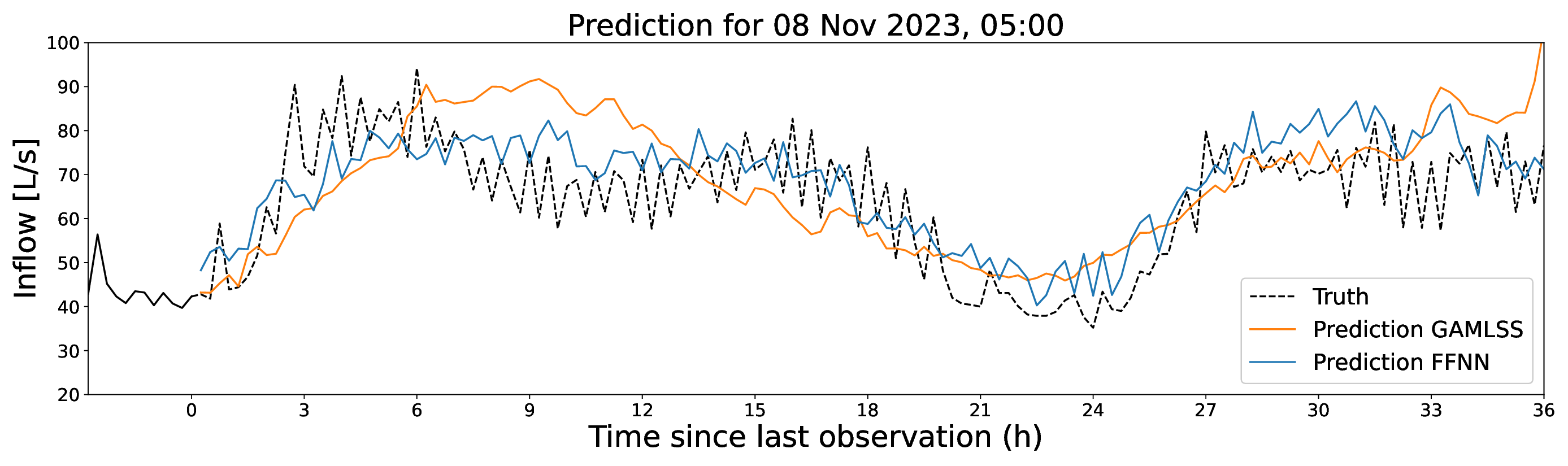}{\caption{Forecast of the inflow volume at Plant B on a test date by both models}\label{fig:probBzlf}}
\end{figure}

\begin{figure}[htbp]
\centering
\includegraphics[width=\textwidth, keepaspectratio]{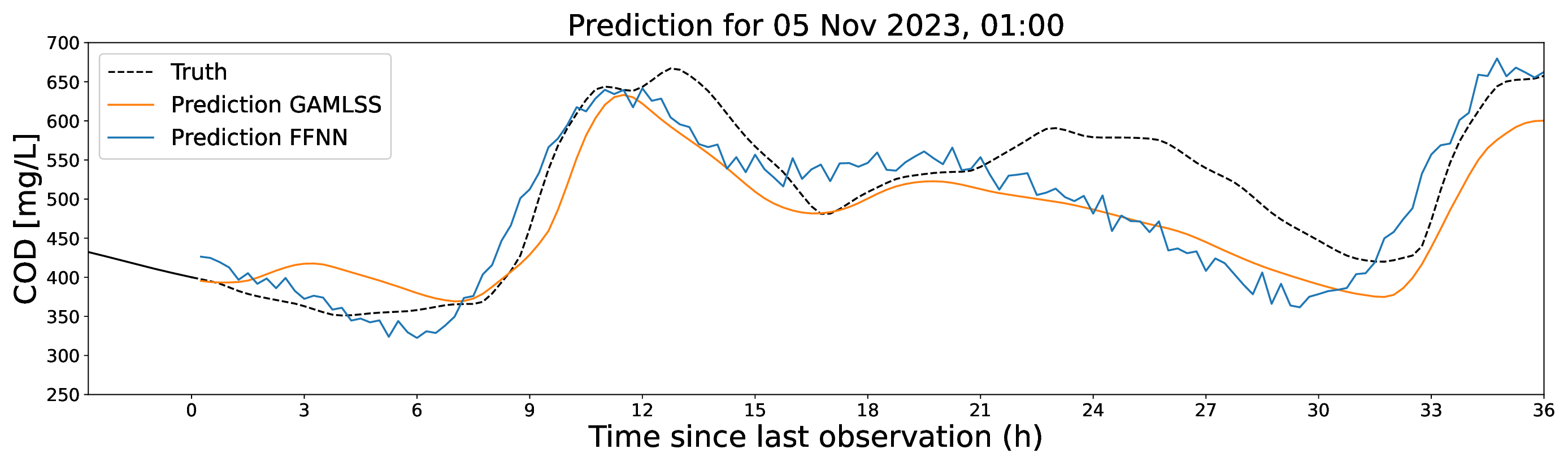}{\caption{Forecast of the COD concentration at Plant B on a test date by both models}\label{fig:probBcsb}}
\end{figure}


\begin{figure}[htbp]
\centering
\includegraphics[width=\textwidth, keepaspectratio]{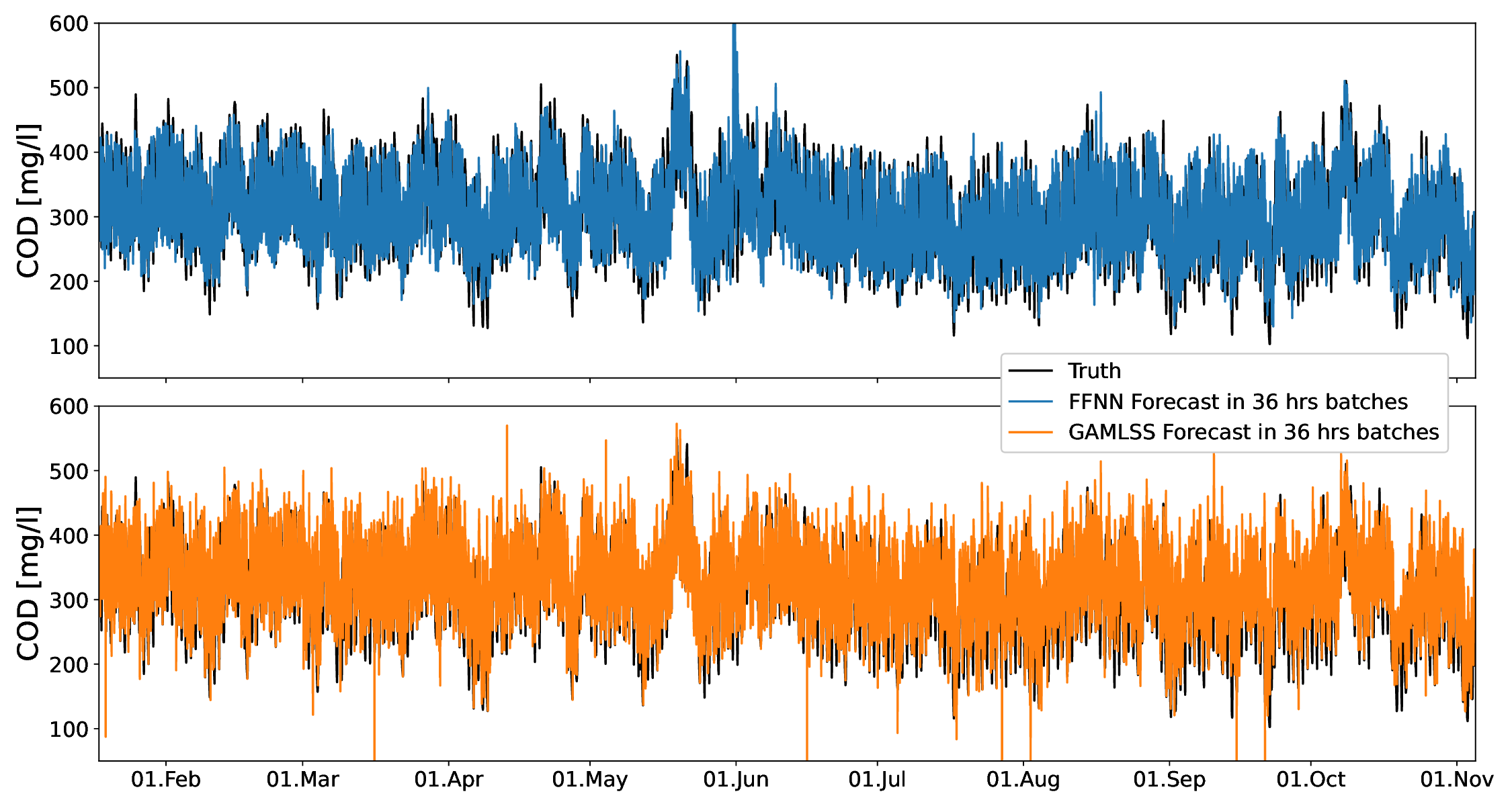}{\caption{COD concentration forecast at Plant A for the whole test period. Predictions are issued in batches of length equal to the forecast window, this means that every 36 hours a new forecast is computed}\label{fig:batchAcsb}}
\end{figure}

\begin{figure}[htbp]
\centering
\includegraphics[width=\textwidth, keepaspectratio]{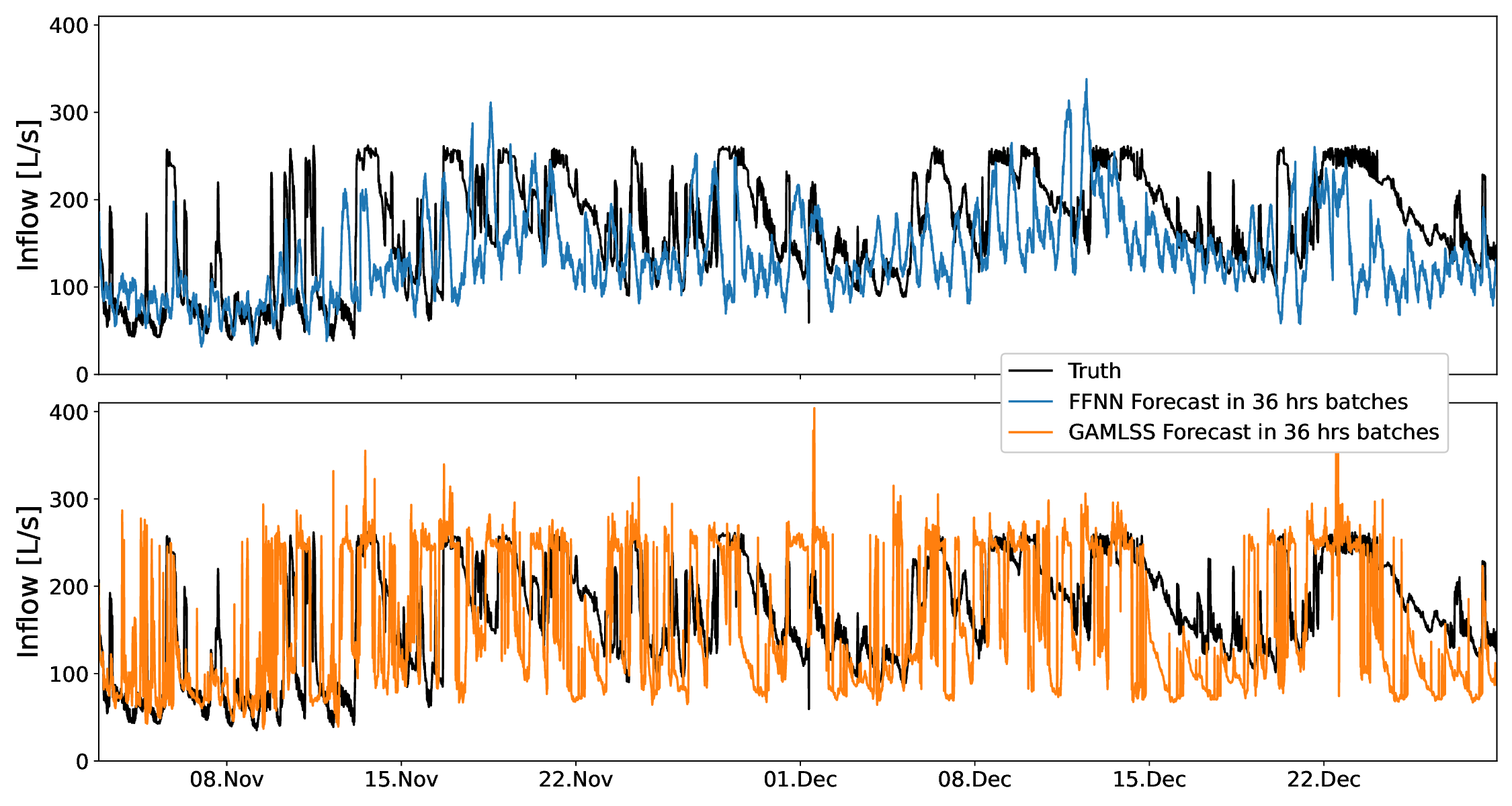}{\caption{Inflow volume forecast at Plant B for the whole test period. Predictions are issued in batches of length equal to the forecast window, this means that every 36 hours a new forecast is computed}\label{fig:batchBzlf}}
\end{figure}

\begin{figure}[htbp]
\centering
\includegraphics[width=\textwidth, keepaspectratio]{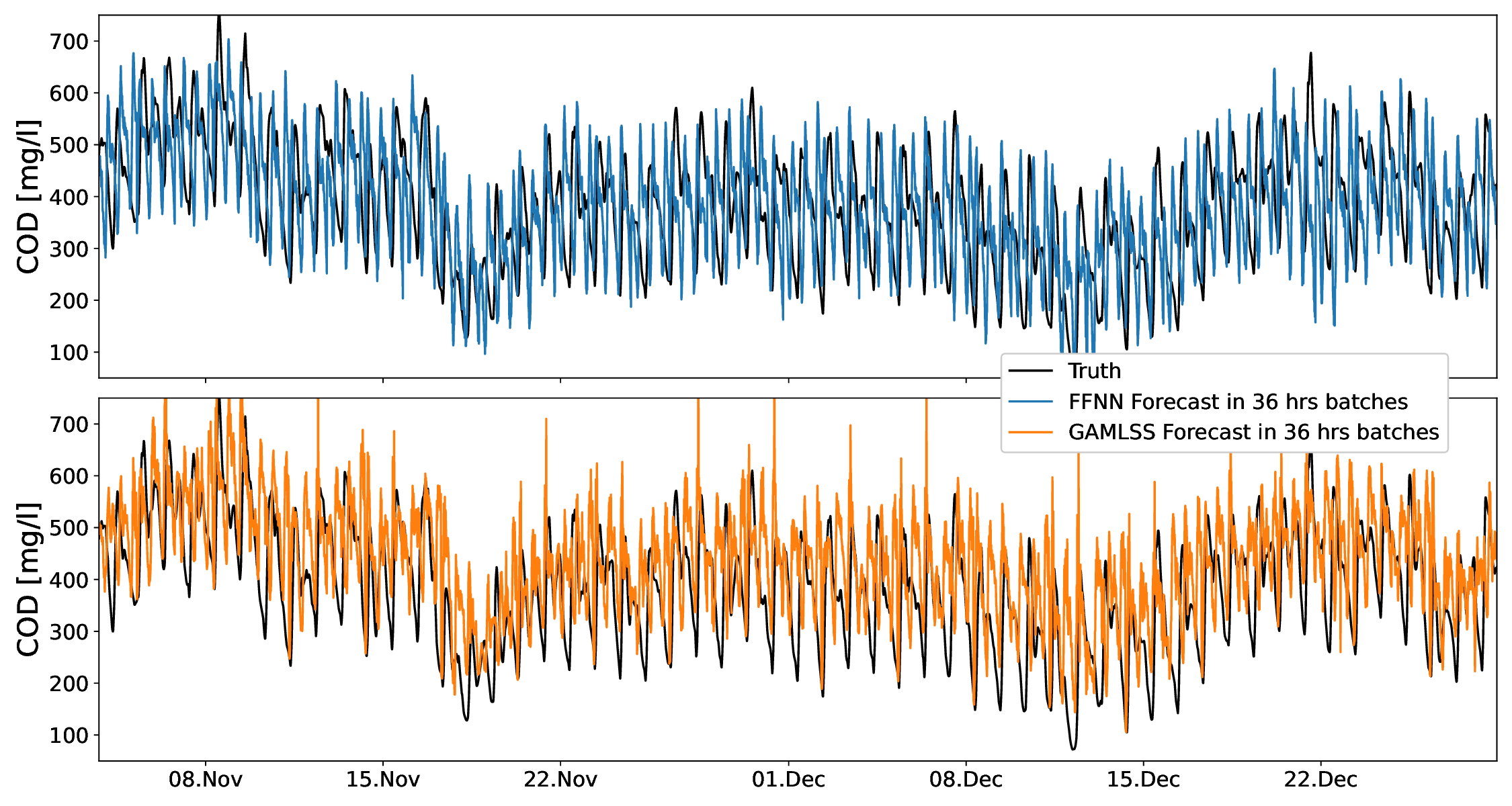}{\caption{COD concentration forecast at Plant B for the whole test period. Predictions are issued in batches of length equal to the forecast window, this means that every 36 hours a new forecast is computed}\label{fig:batchBcsb}}
\end{figure}

\begin{figure}[htbp]
\centering
\includegraphics[width=\textwidth, keepaspectratio]{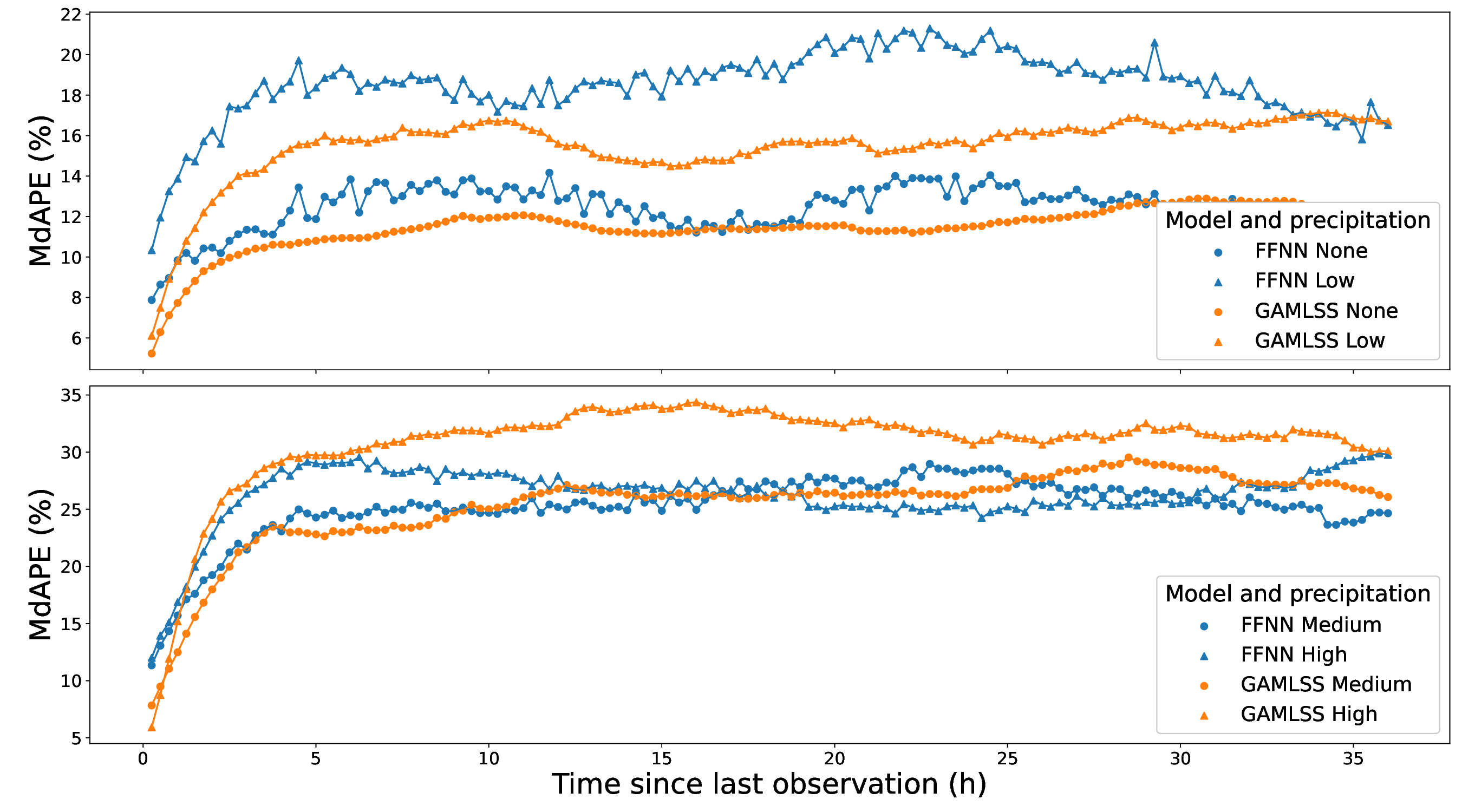}{\caption{Median absolute percentage error of the inflow volume prediction at Plant A across the forecast window for both models by precipitation levels}\label{fig:rainAzlf}}
\end{figure}

\begin{figure}[htbp]
\centering
\includegraphics[width=\textwidth, keepaspectratio]{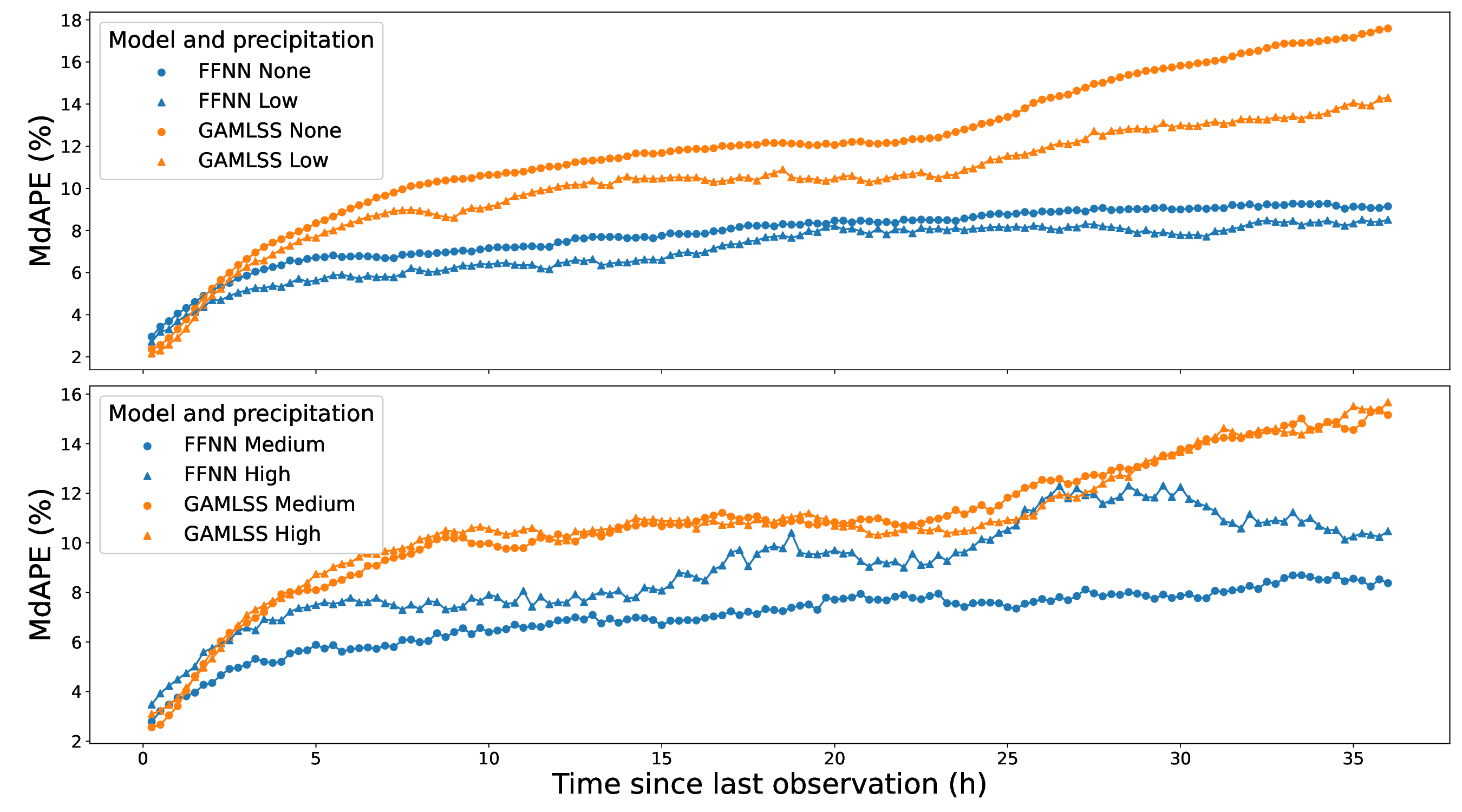}{\caption{Median absolute percentage error of the COD prediction at Plant A across the forecast window for both models by precipitation levels}\label{fig:rainAcsb}}
\end{figure}

\begin{figure}[htbp]
\centering
\includegraphics[width=\textwidth, keepaspectratio]{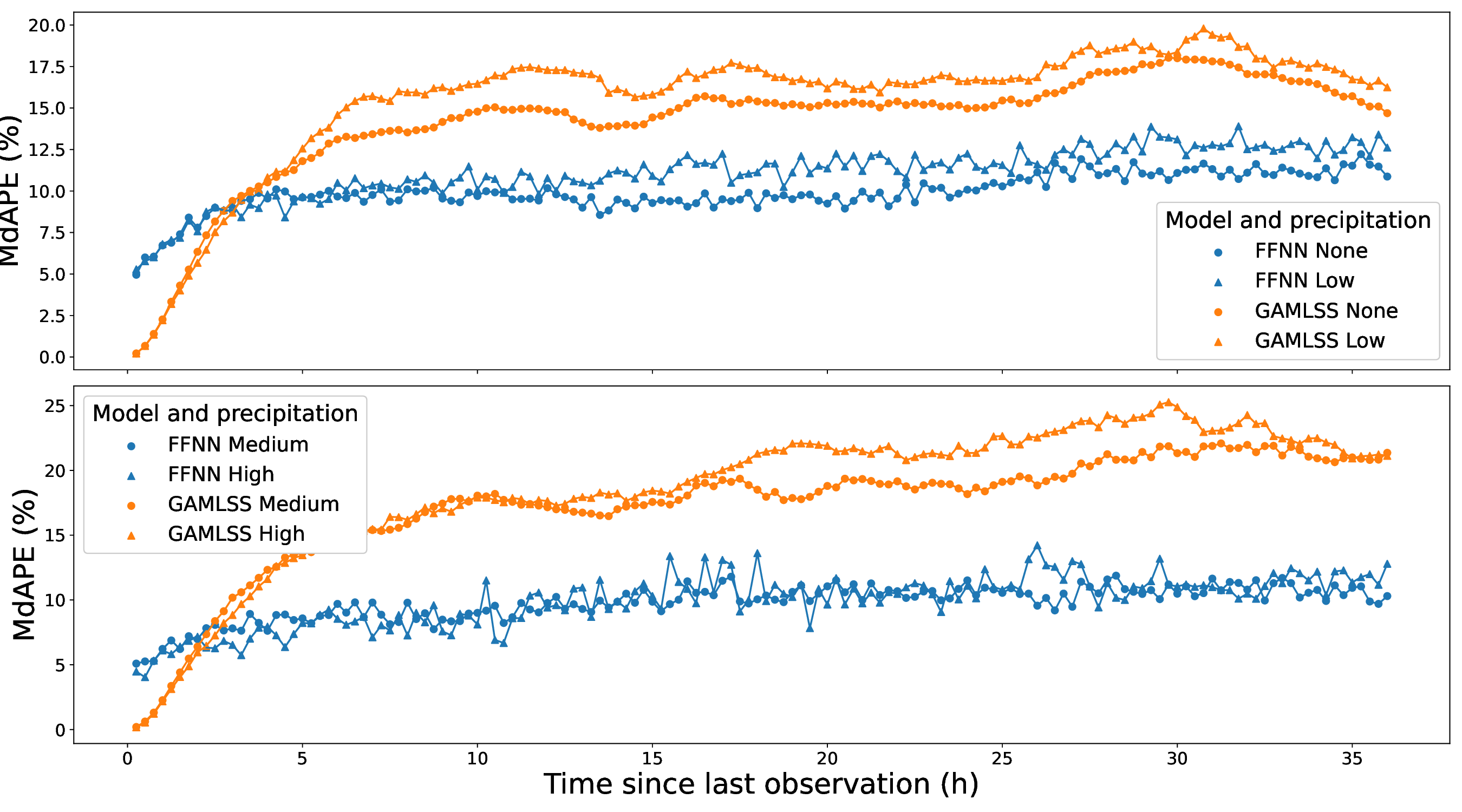}{\caption{Median absolute percentage error of the COD prediction at Plant B across the forecast window for both models by precipitation levels}\label{rainBcsb}}
\end{figure}


\begin{figure}[htbp]
\centering
\includegraphics[width=\textwidth, keepaspectratio]{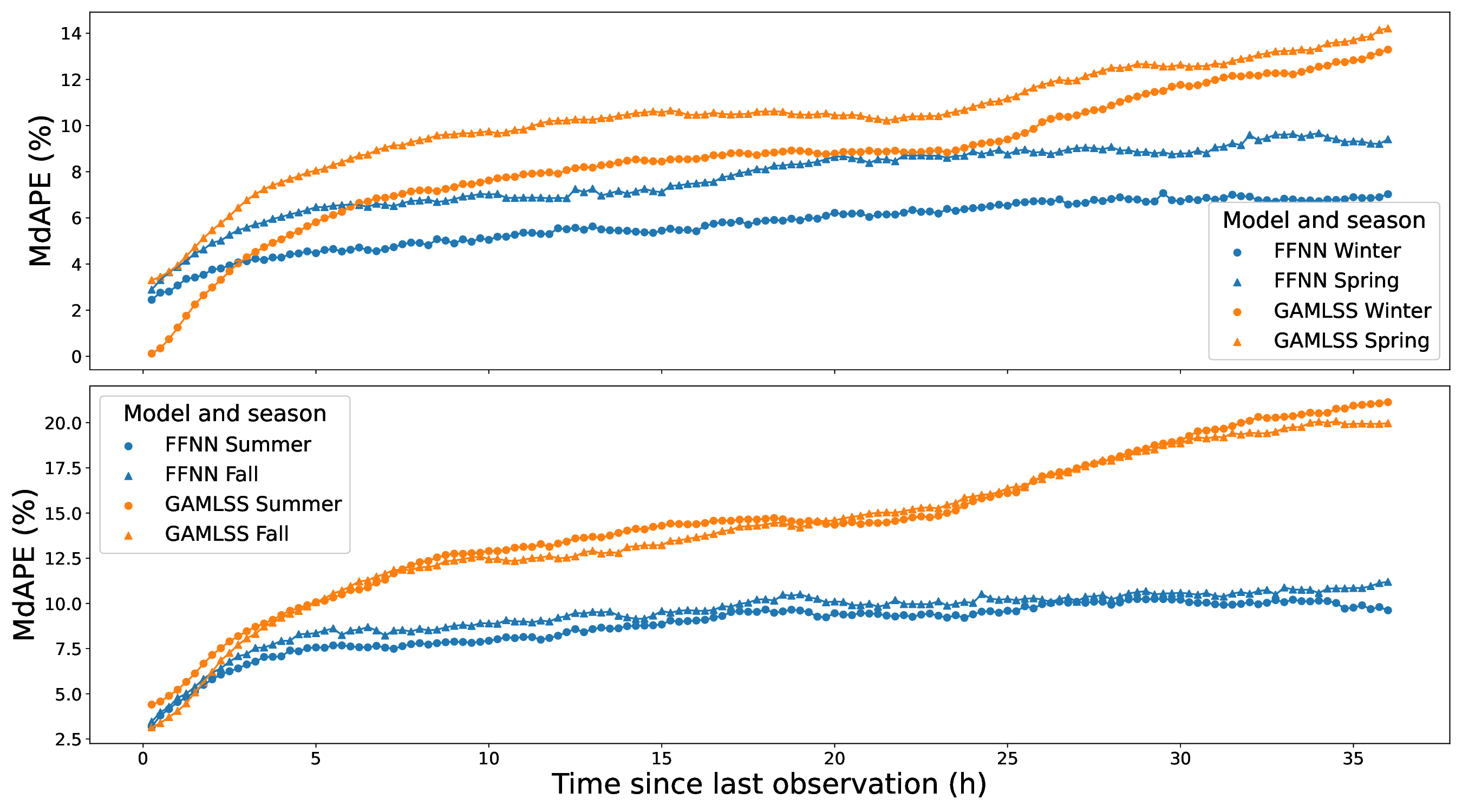}{\caption{Median absolute percentage error of the COD concentration prediction at Plant A across the forecast window for both models by season}\label{fig:seasonAcsb}}
\end{figure}

\begin{figure}[htbp]
\centering
\includegraphics[width=\textwidth, keepaspectratio]{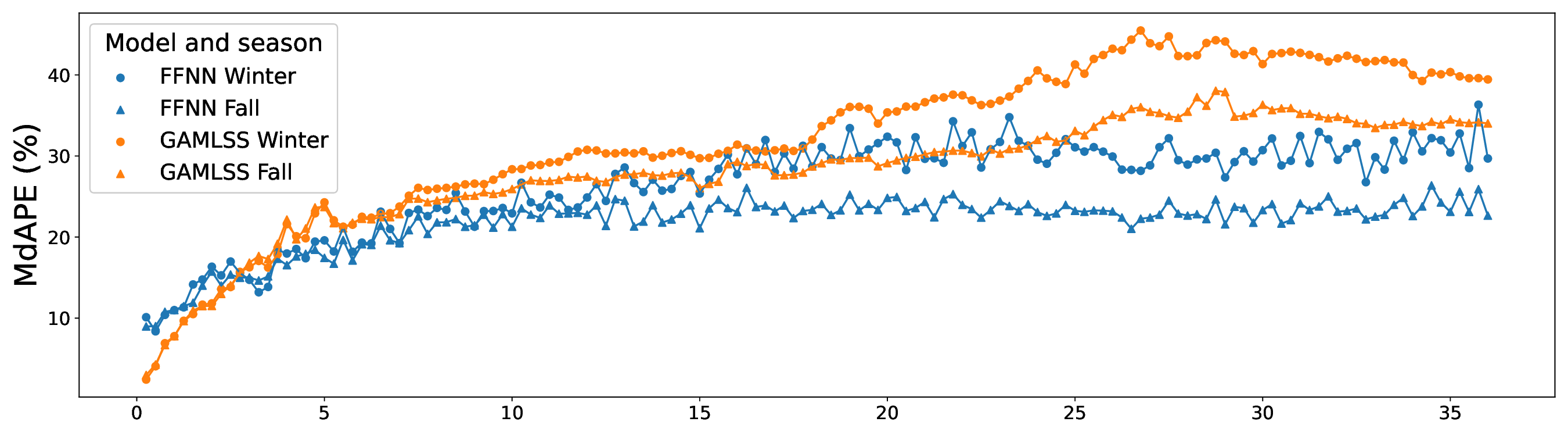}{\caption{Median absolute percentage error of the inflow prediction at Plant B across the forecast window for both models by season}\label{fig:seasonBzlf}}
\end{figure}

\begin{figure}[htbp]
\centering
\includegraphics[width=\textwidth, keepaspectratio]{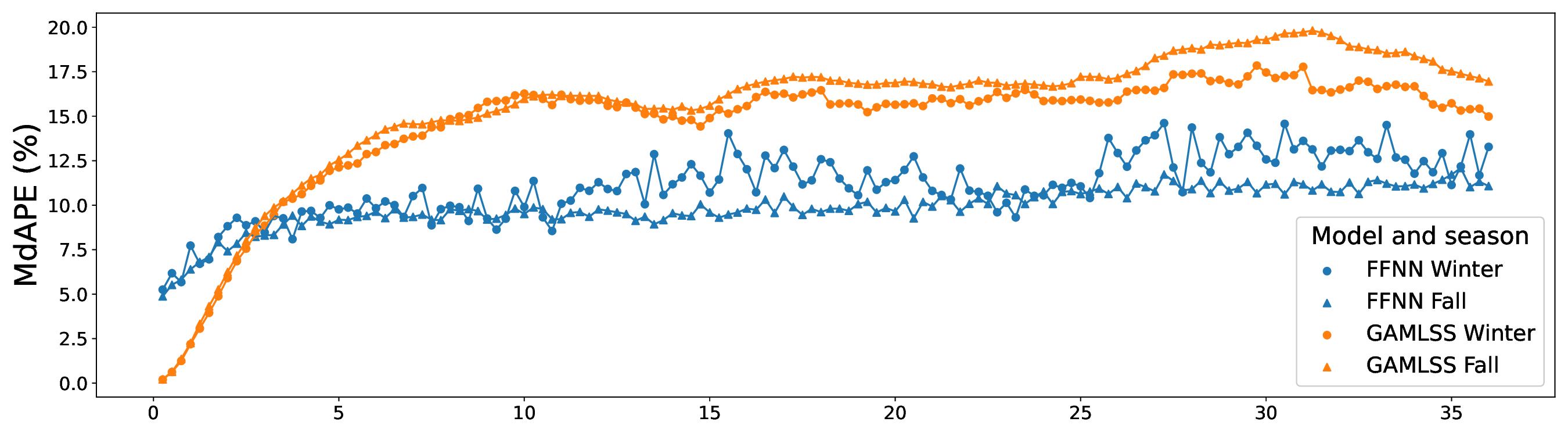}{\caption{Median absolute percentage error of the COD prediction at Plant B across the forecast window for both models by season}\label{fig:seasonBcsb}}
\end{figure}


\begin{figure}[htbp]
\centering
\includegraphics[width=\textwidth, keepaspectratio]{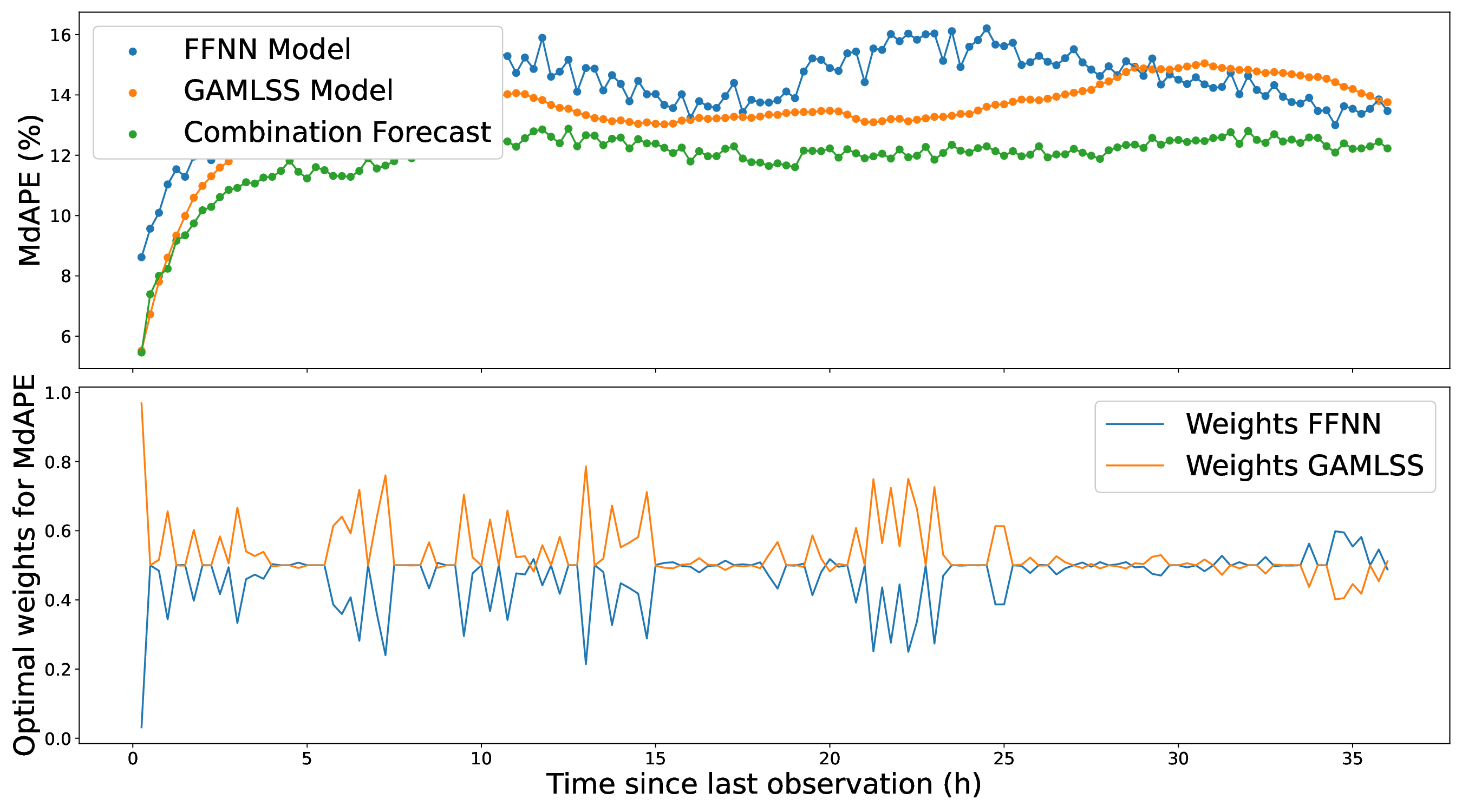}{\caption{Median absolute percentage error of the inflow prediction at Plant A across the forecast window for both models and the ensemble models (top) together with the estimated weights for the forecast combination (bottom) computed to minimize the MdAPE of the ensemble model}\label{fig.ensembleAzlf}}
\end{figure}

\begin{figure}[htbp]
\centering
\includegraphics[width=\textwidth, keepaspectratio]{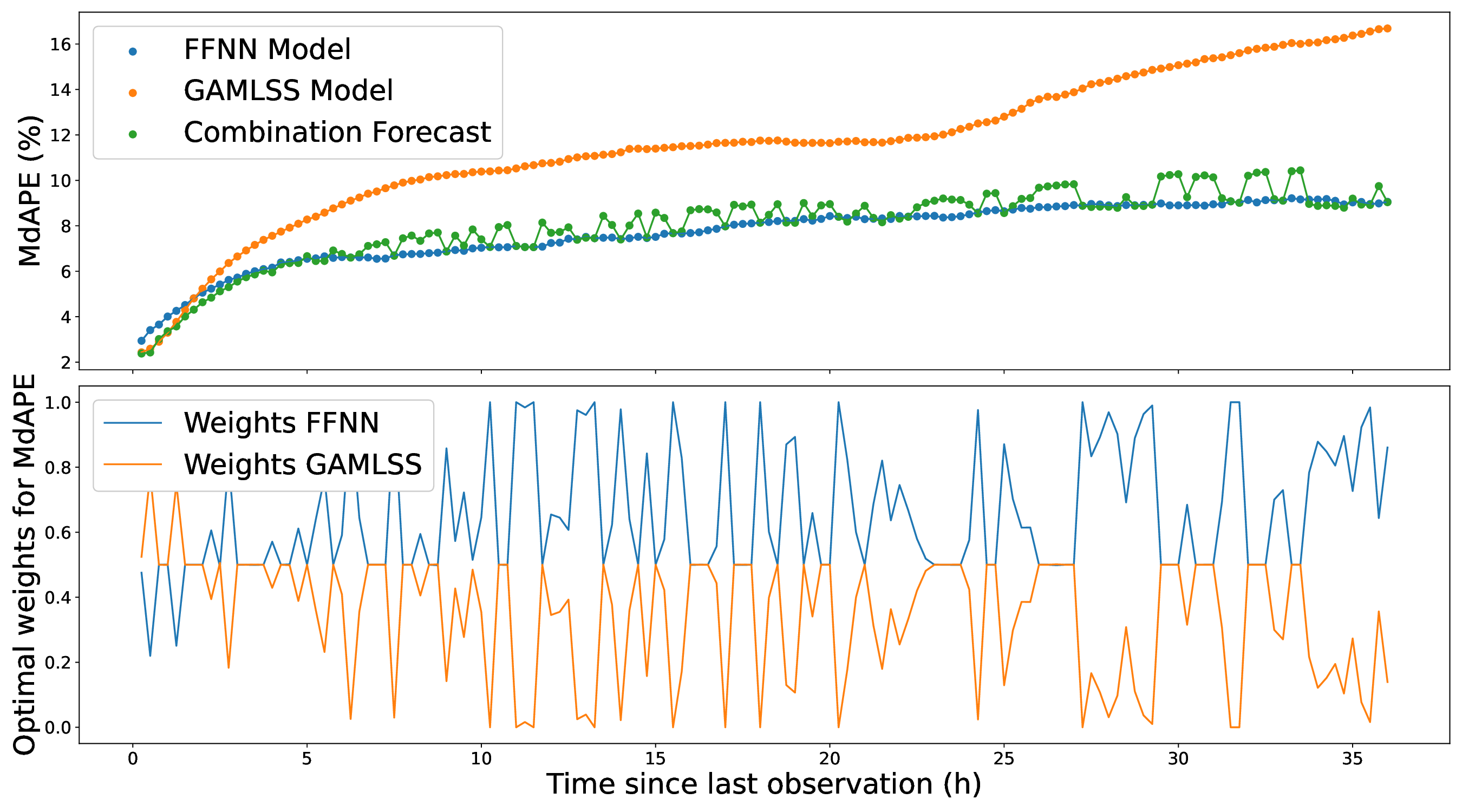}{\caption{Median absolute percentage error of the COD prediction at Plant A across the forecast window for both models and the ensemble models (top) together with the estimated weights for the forecast combination (bottom) computed to minimize the MdAPE of the ensemble model}\label{fig:ensembleAcsb}}
\end{figure}

\begin{figure}[htbp]
\centering
\includegraphics[width=\textwidth, keepaspectratio]{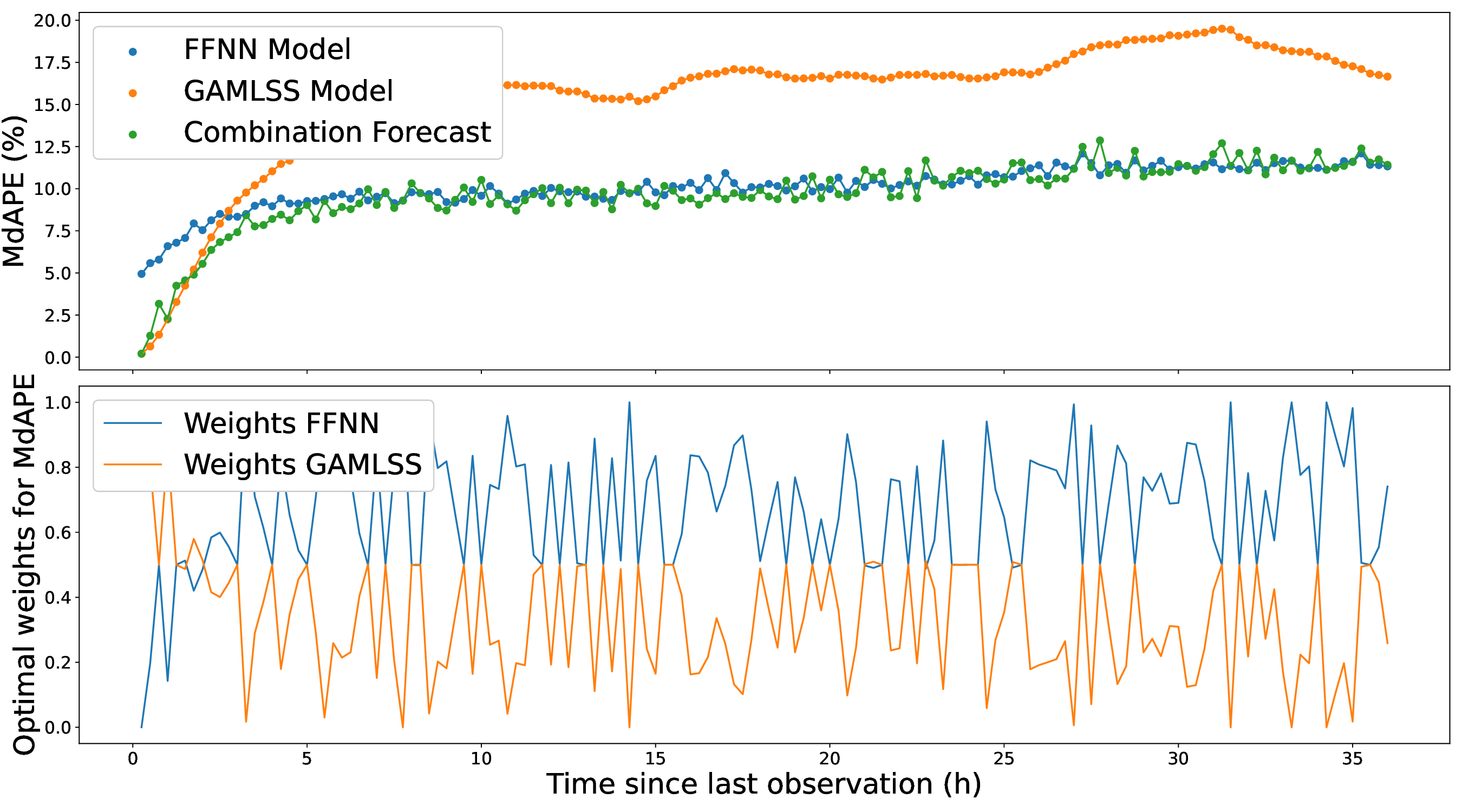}{\caption{Median absolute percentage error of the COD prediction at Plant B across the forecast window for both models and the ensemble models (top) together with the estimated weights for the forecast combination (bottom) computed to minimize the MdAPE of the ensemble model}\label{fig:ensembleBcsb}}
\end{figure}

\begin{figure}
\centering
\includegraphics[width=\textwidth, keepaspectratio]{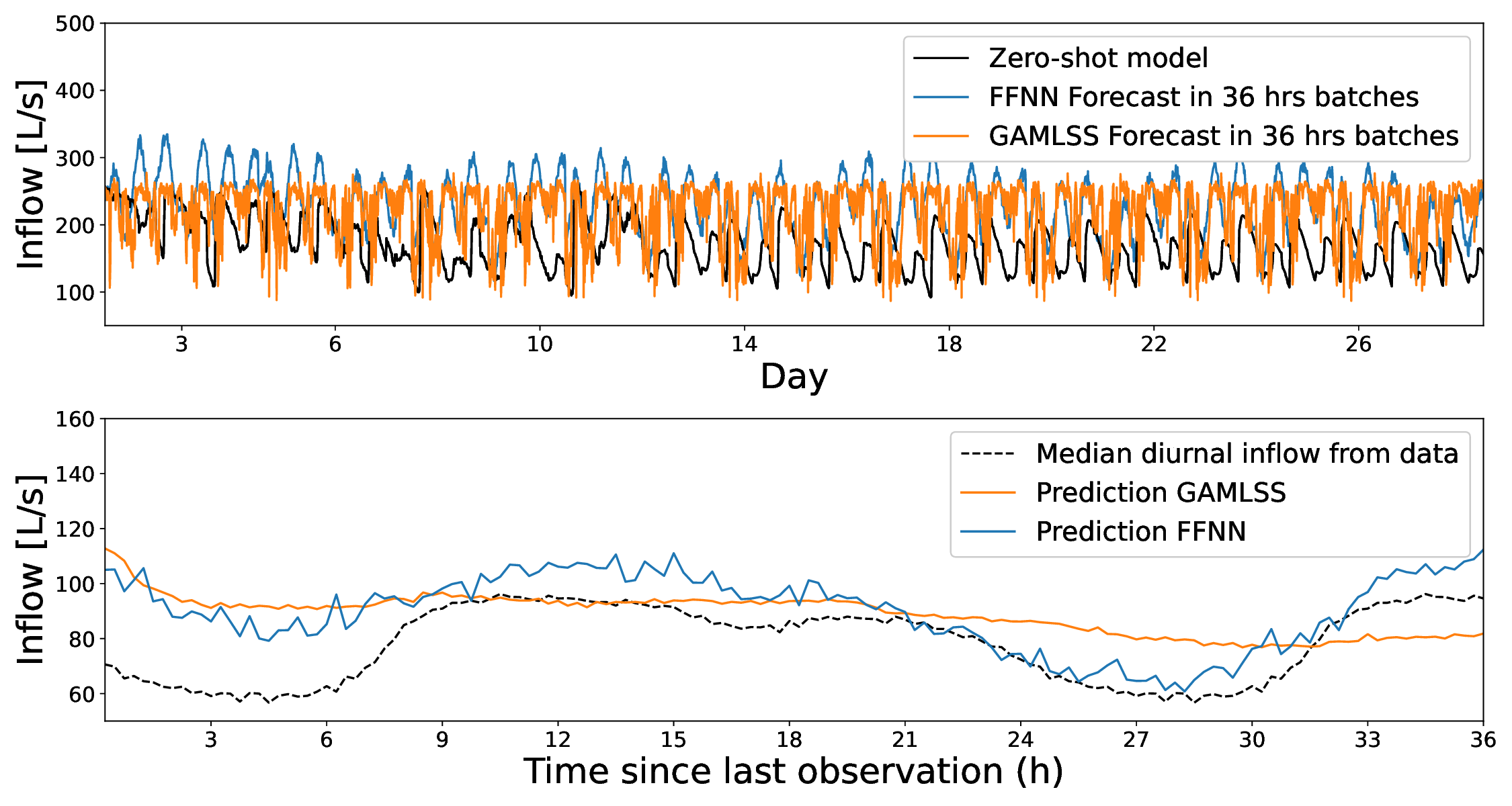}{\caption{Predictions of the inflow volume at Plant B for one month of prolonged intense rainfall (top) and for 36 hours during the dry month (bottom). Predictions of the zero-shot models were generated for the whole month in one run and used as input for each day-ahead prediction generated by the FFNN and GAMLSS model}\label{fig:scenarioB}}
\end{figure}

\begin{figure}[htbp]
\centering
\includegraphics[width=\textwidth, keepaspectratio]{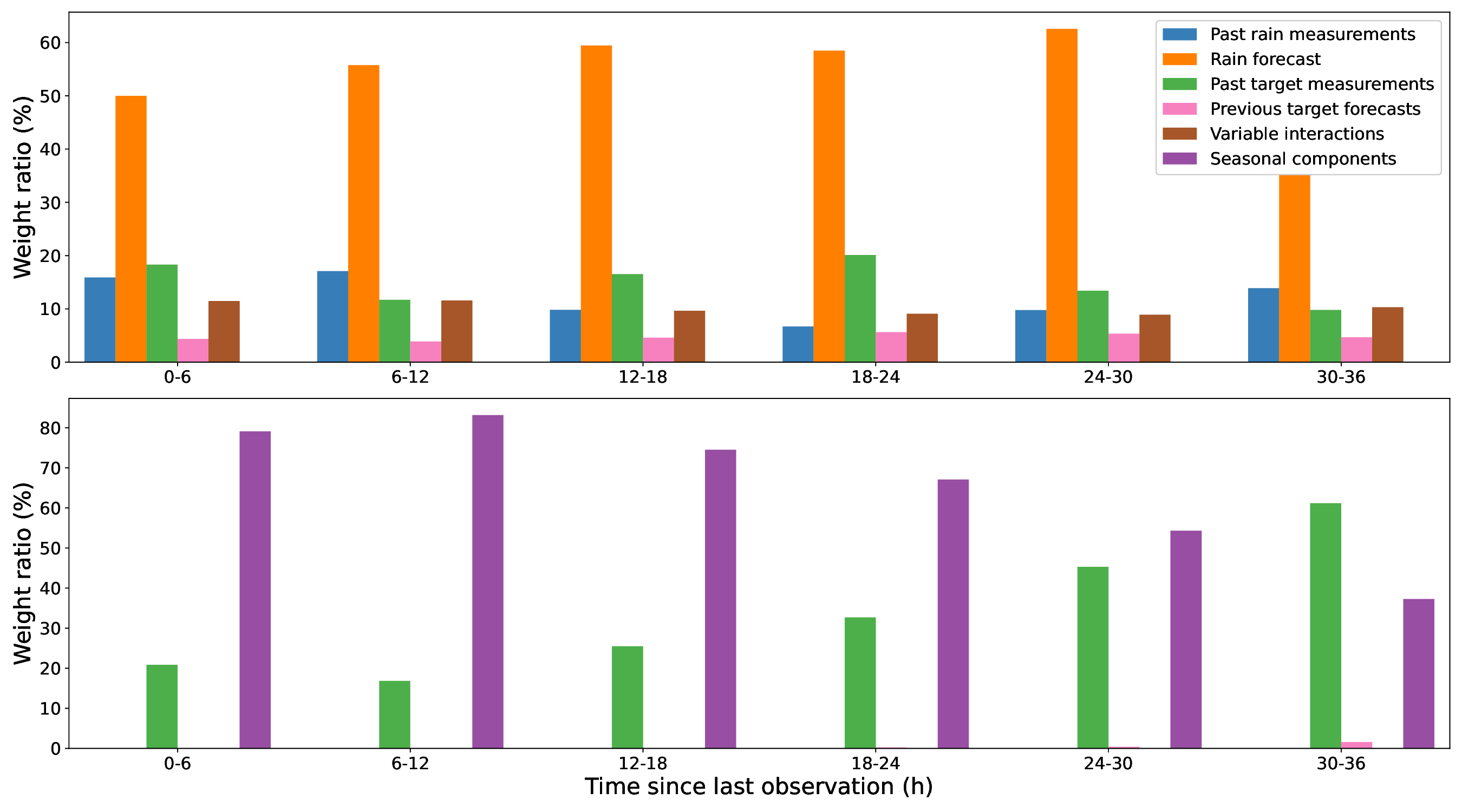}{\caption{Weight ratio of the coefficients of the GAMLSS Equation in the main body for the inflow GAMLSS model (top) and COD GAMLSS model (bottom) at Plant A. For each variable the absolute values of the weights are summed together over the considered forecast interval and across all lag times and thresholds. Weights referring to artificial interaction variables are summed in a cumulative variable. All weights appearing in the seasonal component of  the GAMLSS Equation in the main body are also summed together. We distinguish between coefficients multiplying past measurements from those referring to weather forecasts or model forecasts of the target variable at previous time steps}\label{fig:weightsA}}
\end{figure}

\clearpage
\newpage

\section{Hyperparameter Tuning for FFNN}\label{sec:ffnnTraining}

This section reports the hyperparameter tuning procedure for the FFNN model of Section \ref{sec:FFNN}.
The number of hidden layers between the input and output layer is freely configurable. In this study, results for one hidden layer are presented, though models with two hidden layers were also evaluated. 
The size of each layer, i.e. the number of neurons, is also customizable and an optimal value has to be determined. A further key parameter is the learning rate, which multiplies the gradient at each parameter update, generating a trade-off between fast learning and good convergence. Moreover, an optimal batch size, which specifies the number of training samples used for one model update step, has to be found. To identify the optimal training parameter values and hidden layer size for the prediction task, hyperparameter tuning is performed with the Optuna framework \cite{akiba2019}. To this end, the dataset used for training is further divided: 90\% of the data are used to train the neural network, while the remaining 10\% serves as the basis for result validation. During the optimization process, several parameter combinations are used to train and evaluate the model. The ranges of the training parameters which are employed in the optimization are provided in Table \ref{tab:optunaparameters}.
Each trial in the optimization process is limited to a maximum of 200 epochs. If the validation loss fails to decrease over the last 30 epochs, the training process is terminated early. After 50 optimization trials, the parameter values from the best-performing trial, which are shown for both WWTPs in Table \ref{tab:optunaparameters}, are selected for subsequent use.

A common issue in neural networks is overfitting, which often arises in complex models, such as those with many hidden layers or neurons, or with large weight values. Several regularization techniques are used to constrain parameter values. The Adam optimizer used in PyTorch applies a $l_2$ regularization, which adds the squared weight values as a penalty to the loss function. To prevent overfitting caused by network size, dropout is applied, which means the output of certain neurons is set to zero. These are randomly chosen with probability determined by the dropout rate \cite{echamsi2025}. The following table reports the parameters chosen for the tuning 

\begin{table}[htbp]
\caption{Parameter values used for hyperparameter tuning with Optuna and results for the best-performing trial for each WWTP.}\label{tab:optunaparameters}{	\begin{tabular}{lrcrr}
		Parameter           & Value range (Optuna)        & Step size & Values WWTP A & Values WWTP B \\ \midrule
		Hidden layer size  & 64 - 1024      & 64        & 384 & 640 \\
		Dropout rate       & 0.0 - 0.7      & 0.1       & 0.3 & 0.1 \\
		Learning rate       & $10^{-5}$ - $10^{-2}$    & -         & $2.3 \times 10^{-4}$ & $1.8 \times 10^{-5}$ \\
		Weight decay		 & $10^{-6}$ - $10^{-4}$    & -         & $1.9 \times 10^{-6}$ & $1.3 \times 10^{-5}$ \\
		Batch size          & 128, 256, 512, 1024 & -         & 256 & 256 \\
		\hline            &                & & &
	\end{tabular}}
\end{table}

\section{Hyperparameter tuning for GAMLSS}\label{sec:tuning}

In this section we report the hyperparameter tuning procedure followed for the GAMLSS model presented in Section \ref{sec:GAMLSS}.
Training the model of Equation \ref{eq:githetaisum} involves estimating the autoregressive coefficients $ \beta^{AR}_{i,v,l,\tau}$, the seasonal coefficients $\beta^{S}_{i,a,w,d}$ and calibrating hyperparameters including time lags $L_{i,v}$ and thresholds $T_{i,v}$. We follow the calibration strategy proposed in \cite{sonnenschein23}, which consists of two steps. First, the location parameter $\xi$ is approximated using LASSO regression \cite{lasso}, serving as the starting point for subsequent training of all four parameters using ADAM gradient descent \cite{adam}. 

In the first step, the estimated coefficients $\hat{\beta}$ for the location parameter $\xi$ are chosen to minimize the mean squared residuals, with the $l_1$ norm being penalized by a factor $\lambda_{\mathrm{LASSO}}$ to prevent overfitting. This is achieved by minimizing the following objective function
\begin{equation*}
    \hat{\beta} = \min_{\beta}\left( \frac{1}{N}\lVert \mathbf{y} - \mathbf{x}^{\top}\boldsymbol{\beta} \rVert_2^2 + \lambda_{\mathrm{LASSO}} \lVert \boldsymbol{\beta} \rVert_1  \right),
\end{equation*}
where $\mathbf{y}$ is the length-$N$ time series of true measured inflow or COD, and $\bar{x}^{T}\bar{\beta}$ represents the value for $g_{\xi} = \xi$ according to Equations \ref{eq:gamlss} and  \ref{eq:githetaisum}. Following the approach of \cite{sonnenschein23}, the hyperparameter $\lambda_{\rm LASSO}$ is tuned  using an exponential grid search with respect to the Bayesian Information Criterion defined in Equation \ref{eq:BIC}.

In the second tuning step, we estimate the parameters of the full probabilistic model in Equation \ref{eq:githetaisum} using ADAM gradient descent to minimize the penalized-likelihood function
\begin{equation}\label{eq:likeli}
    L = - \log (\mathcal{L}(\boldsymbol{\beta}_{\gamma}, \boldsymbol{\beta}_{\xi}, \boldsymbol{\beta}_{\delta}, \boldsymbol{\beta}_{\lambda} | \mathbf{y})) + \alpha \mathrm{MSE},
\end{equation}
where $\mathcal{L}$ is the likelihood function, $\boldsymbol{\beta}_{\gamma}, \boldsymbol{\beta}_{\xi}, \boldsymbol{\beta}_{\delta}, \boldsymbol{\beta}_{\lambda}$ are the coefficient vectors of Equation \ref{eq:githetaisum} for each JSU parameter and $\mathbf{y}$ denotes the true observed values, see \cite{sonnenschein23}. The weight $\alpha$, which penalizes the likelihood with the mean squared error (MSE), is set to $10$, based on preliminary experimental results. 
The Bayesian Information Criterion BIC associated with the likelihood function $\mathcal{L}$ for a model with $k$ parameters and $N$ observations is computed as
\begin{equation}\label{eq:BIC}
    \mathrm{BIC} = k\log (N) - 2 \log(\mathcal{L}).
\end{equation}

We estimate the parameters in a cyclic scheme, as this was reported to improve convergence in  \cite{sonnenschein23}. The value of $\xi$ estimated via LASSO regression is used as the initial value for $\xi$ in ADAM gradient descent. The initial values for $\gamma $ and $ \lambda$ are set to $0$, while $\delta$ is set to a trainable constant, independent of the model inputs. This choice was motivated in \cite{sonnenschein23} by the sensitivity of $\delta$ to outliers. 

Additional hyperparameters to tune include the number of thresholds $T_{i,v}$, the number of lags $L_{i,v}$ and the number of steps over which precipitation levels are summed to compute the cumulative precipitation variable.  We tested several combinations of threshold numbers and selected the optimal combination based on the BIC. Interestingly, the lowest BIC for both COD datasets was achieved without thresholds, suggesting an almost linear relationship, whereas the models predicting inflow use up to 15 thresholds per variable.  

The lag times were set to $L_{i,v} =  \{\SI{15}{\min}, \SI{30}{\min}, \dots, \SI{36}{\hour}\}$ except for the inflow model for Plant B, where due to computational issues we only consider the first $\SI{12}{\hour}$. This choice is motivated by the fact that the FFNN model also uses measurement data over the previous 36 hours as input. Moreover, in the original model of \cite{sonnenschein23} a lag time of $1.5$ hours was used for a forecast window of $2.5$ hours, suggesting that the lag time should approximately match the prediction horizon. 
The number of time steps used to define the cumulative precipitation variable was selected based on BIC for each model: 12 steps for the inflow model and 3 for the COD model of Plant A, and 7 for inflow and 10 for COD of Plant B.

\begin{table}[htbp]
\caption{Best configurations for the GAMLSS models' parameters. $L$ represents the number of lags, that is the time steps in the past over which input variables are considered. $T_{y}, T_{\mathrm{rain}}, T_{\mathrm{fore}}$ and  $T_{\mathrm{inter}}$ represent the number of thresholds considered for the target variable (autoregressive component), past rain measurements, rain forecasts and artificial interaction variables, respectively. $N_{\mathrm{cr}}$ denotes the number of steps over which past rain values are summed for the cumulative precipitation variable.}\label{tab:parms}{	\begin{tabular}{@{}lcccccc@{}}
		Target & $L$ &  $T_{y}$ &$T_{\mathrm{rain}}$ &$T_{\mathrm{fore}}$ & $T_{\mathrm{inter}}$ & $N_{\mathrm{cr}}$  \\
		\midrule
		Plant A Inflow & 144 & 15 & 15 & 5  & 3 & 12 \\
		Plant A COD    & 144 & 1  & 0  & 0  & 0 & 3 \\
		Plant B Inflow   & 48  & 15 & 15 & 15 & 3 & 7 \\
		Plant B COD      & 144 & 1  & 0  & 0  & 0 & 10 \\

		\hline       
	\end{tabular}}
\end{table}

\end{appendix}

\bibliographystyle{plain}
\bibliography{references}

\end{document}